\documentclass[11pt,a4paper]{article}

\usepackage[top=0.83in,bottom=0.83in,left=0.90in,right=0.90in]{geometry}
\usepackage[T1]{fontenc}
\usepackage[utf8]{inputenc}
\usepackage{lmodern}
\usepackage{microtype}
\usepackage{amsmath,amssymb,amsthm,mathtools}
\usepackage{booktabs,array}
\usepackage{float}
\usepackage{flafter}
\usepackage{xcolor}
\usepackage{tikz}
\usetikzlibrary{arrows.meta}
\usepackage{algorithm}
\usepackage{algpseudocode}
\usepackage[colorlinks=true,linkcolor=teal!65!black,citecolor=teal!65!black,urlcolor=teal!65!black]{hyperref}
\usepackage[capitalise,noabbrev]{cleveref}
\makeatletter
\providecommand{\theHALG@line}{}
\renewcommand{\theHALG@line}{\thealgorithm.\arabic{ALG@line}}
\makeatother

\definecolor{ink}{HTML}{162F46}
\definecolor{accent}{HTML}{076C68}
\definecolor{muted}{HTML}{4A6072}
\definecolor{rulegray}{HTML}{B4C5CA}
\definecolor{tint}{HTML}{EAF4F3}
\definecolor{highlight}{HTML}{A44B2D}

\newtheorem{theorem}{Theorem}[section]
\newtheorem{lemma}[theorem]{Lemma}
\newtheorem{proposition}[theorem]{Proposition}
\newtheorem{corollary}[theorem]{Corollary}
\theoremstyle{remark}
\newtheorem{remark}[theorem]{Remark}
\theoremstyle{definition}
\newtheorem{example}[theorem]{Example}

\newcommand{\R}{\mathbb{R}}
\newcommand{\Lout}{\mathcal{L}}
\newcommand{\Rout}{\mathcal{R}}
\newcommand{\bin}{\mathrm{bin}}

\newcommand{\abs}[1]{\lvert #1 \rvert}
\newcommand{\norm}[1]{\lVert #1 \rVert}
\newcommand{\floor}[1]{\lfloor #1 \rfloor}
\newcommand{\ceil}[1]{\lceil #1 \rceil}
\newcommand{\M}{\mathcal{M}}
\newcommand{\flR}{\operatorname{floor}_R}

\title{The Complexity of Exact Quantization with Scaled Codebooks}
\author{%
  Zijing Wei \quad Sutong Huang \quad Yiping Tao \quad Siyuan Hua\\[1pt]
  Tianxiao Tang \quad Rui Zhang \quad Shaozhi Liu\\[4pt]
  Alibaba Group Holding Limited\\[1pt]
  {\small\texttt{\{feishi.wzj, huangsutong.hst, yiping.typ, huasiyuan.hsy,}}\\
  {\small\texttt{tianxiao.ttx, zr466147, shaozhi.liu\}@alibaba-inc.com}}%
}
\date{\vspace{-1.2em}}

\begin{document}
\maketitle

\begin{abstract}
We study squared-error quantization of an unsorted vector in $\R^D$ using a fixed finite codebook of at least two levels scaled by a shared real gain, a basic subproblem in weight and KV-cache quantization, vector search, matrix approximation, and noncoherent detection.
At a fixed gain, nearest-level rounding takes one pass. As the gain varies, the codeword changes at $O(D)$ midpoint crossings. Sorting the crossings or processing them with a heap takes $O(D\log D)$ time ($O(2^b D\log D)$ on $b$-bit symmetric uniform grids).

We prove that even though consecutive crossings can be arbitrarily close, a bucket width computed in advance suffices to preserve an optimal codeword.
This allows us to solve the problem exactly without sorting crossings within buckets. On a real RAM with unrestricted floor, we obtain $\Theta(D)$ time for any fixed codebook and $O(2^b D)$ time for symmetric uniform grids with $2^b$ levels, uniformly over $b\ge 2$.
On multi-bit RaBitQ grids, our encoder with residual pruning was substantially faster than all four exact baselines across eight benchmark settings.

For fixed codebooks other than $\{-a, +a\}$, deterministic algebraic computation trees without floor still require $\Theta(D\log D)$ steps in the worst case even to output one optimal gain. For the same codebooks, restricting floor to $[0, R)$ yields optimal worst-case time $\Theta(D\ceil{\log_R D})$ for $2\le R\le D$.
\end{abstract}

\section{Introduction}
\label{sec:intro}

Exact quantization with a shared scale has reappeared across more than four decades of research, from image compression~\cite{OLearyPeleg1983} and noncoherent communication~\cite{RyanCollingsClarkson2007} to neural network and KV-cache quantization~\cite{Idelbayev2021,HooperEtAl2024,LinWan2026,LiEtAl2026} and approximate nearest neighbor search~\cite{GongKVL2012,GaoLong2024,GaoEtAl2025}.
A recurring feature of exact solvers on unsorted inputs is their reliance on sorting or priority queues.
Is this sorting cost inherent?

Given an unsorted nonzero vector $y\in\R^D$ and a fixed finite real codebook $\mathcal C=\{\beta_0<\dots<\beta_{K-1}\}\subset\R$ ($K\ge 2$), we seek a shared gain $\alpha\ge 0$ and a codeword $\hat c\in\mathcal C^D$ minimizing $\norm{y-\alpha\hat c}_2^2$. The levels may be asymmetric or unevenly spaced. We also treat signed gains $\alpha\in\R$.

Jointly optimizing over the continuous gain $\alpha$ and the $K^D$ discrete codewords $\hat c\in\mathcal C^D$ is nonconvex.
For a fixed codeword $\hat c\neq 0$, the least-squares gain is $\alpha=\max(y^\top\hat c,0)/\norm{\hat c}_2^2$. For a fixed gain $\alpha>0$, we can factor out $\alpha^2$ and use the reciprocal scale $t=1/\alpha$ to write
\[
  \norm{y-\alpha\hat c}_2^2 = \alpha^2 \sum_{i=1}^D (t y_i - \hat c_i)^2,
\]
so each scaled coordinate $t y_i$ can be rounded independently to its nearest level in $\mathcal C$.
Alternating between these two closed-form updates can stall in a local minimum~\cite{Idelbayev2021}.

The same rounding rule lets us search globally. At any optimal gain $\alpha_*>0$, a paired optimal codeword rounds each $t_*y_i$ to a nearest level, where $t_*=1/\alpha_*$. As $t$ increases, each $ty_i$ crosses at most $K-1$ midpoints $(\beta_{j-1}+\beta_j)/2$, leaving at most $D(K-1)+1$ intervals on which the rounded codeword is constant.
For fixed $K$, recomputing the error on every interval can take $O(D^2)$ time. A sweep instead updates $A=y^\top\hat c$ and $B=\norm{\hat c}_2^2$ in constant time per crossing.

The cost then lies in finding the next crossing. For fixed $K$, Idelbayev et al.~\cite[footnote~1]{Idelbayev2021} can sweep presorted inputs in linear time. On unsorted inputs, earlier methods spend $O(D\log D)$ time sorting magnitudes or values~\cite{OLearyPeleg1983,GongKVL2012} or the critical scales themselves~\cite{RyanCollingsClarkson2007}. On $b$-bit uniform grids, Gao et al.~\cite{GaoEtAl2025} enumerate the crossings with a min-heap in $O(2^b D\log D)$ time.

These sweeps process every crossing in order, even when we seek only one optimal gain. We show that finding such a gain can still require $\Omega(D\log D)$ steps with arithmetic and comparisons alone. With unit-cost floor, however, we can group nearby crossings and recover an exact optimum in linear time for any fixed codebook.

Consider $\mathcal C=\{-1,0,1\}$ and $y=(10,27,1,11)$, with $N=4$ nonzero coordinates, $S=\sum_i\abs{y_i}=49$ and $\norm{y}_2^2=951$.
As $t=1/\alpha$ passes $\tau_i=1/(2y_i)$, coordinate $i$ rounds to $1$. The first $k>0$ crossings select the $k$ largest coordinates. If their sum is $A$, this prefix gives gain $A/k$ and error reduction $A^2/k$.
For this codebook, the crossings on either side of an interior optimum must be more than $1/(2S)=1/98$ apart (\cref{lem:separation}). We can therefore use buckets of width $1/98$ and score only the last prefix in each bucket. The crossings for $10$ and $11$ fall in the same bucket since $\floor{49/10}=\floor{49/11}=4$. The last crossing, at $t=1/2$, goes into the outer bucket $\Rout$ (\cref{sec:direct-sub}). The table lists the crossings in scale order for comparison.
\begin{center}
\small
\begin{tabular}{@{}lrrll@{}}
\toprule
Entering coordinate & $k$ & Error reduction $A^2/k$ & Bucket & Scored? \\
\midrule
$y_2 = 27$ ($\tau_2 = 1/54$) & $1$ & $27^2/1 = 729$ & $1$ & Yes \\
$y_4 = 11$ ($\tau_4 = 1/22$) & $2$ & $38^2/2 = 722$ & $4$ & No (merged) \\
$y_1 = 10$ ($\tau_1 = 1/20$) & $3$ & $48^2/3 = \mathbf{768}$ & $4$ & Yes (optimum) \\
$y_3 = \phantom{0}1$ ($\tau_3 = 1/2$) & $4$ & $49^2/4 = 600.25$ & $\Rout$ & Yes \\
\bottomrule
\end{tabular}
\end{center}
The second prefix lasts only $1/20-1/22=1/220$, too short to be optimal. The scan goes straight from $k=1$ to $k=3$, skipping the dip at $k=2$.
The optimal prefix recovers $\hat c^*=(1,1,0,1)$, optimal gain $\alpha_*=48/3=16$ (reciprocal scale $t_*=1/\alpha_*=1/16$), and squared error $951-768=183$.

This scan takes linear time because unrestricted floor turns each rescaled crossing into an array index in one step. How much time we save depends on the range of integers a single floor call can return.

\subsection{Main Results}

Fix a finite codebook $\mathcal C$ with at least two levels. For $\mathcal C=\{-a,+a\}$ ($a>0$), matching signs solves the problem in linear time without floor. For all other codebooks, \cref{tab:summary,cor:asym-dichotomy} give the deterministic bounds for both nonnegative and signed gains. Constants indexed by $\mathcal C$ may depend on its size and spacing.

\paragraph{Unrestricted floor and uniform grids.}
With unit-cost floor and indexing (\cref{sec:machine}), direct bucketing takes $\Theta_{\mathcal C}(D)$ time and $O_{\mathcal C}(D)$ space for any fixed codebook (\cref{thm:direct,prop:reads}).
On a $b$-bit symmetric uniform grid, the $N$ nonzero coordinates give $E=N(2^{b-1}-1)$ crossings. Two counting sorts reduce the $O(2^bD\log D)$ heap sweep~\cite{GaoEtAl2025} to $O(D+E)$ time (\cref{thm:rabitq}). Adaptive subdivision of buckets within successive blocks gives the same worst-case time with $O(D)$ workspace, uniformly over $b\ge2$ (\cref{cor:linear-space}).

Our C++ encoder sets the bucket width from the gap bound in \cref{lem:separation} and uses rounding residuals to skip intervals that cannot contain an optimal scale. On RaBitQ grids, moving from 4 to 8 bits increased the number of potential crossings per nonzero coordinate about 18-fold, yet encoding time per vector rose by a factor of only $1.60$ to $2.01$ across four datasets (\cref{app:bench}).
\filbreak
\paragraph{ACT and bounded-floor complexity.}
An algebraic computation tree (ACT) uses exact arithmetic, square roots and comparisons, with no floor or indirect addressing. For $D\ge2$, its optimal worst-case time is $\Theta_{\mathcal C}(D\log D)$, even to output one optimal gain or rounding scale (\cref{sec:models}) on unit vectors.
Our \emph{bounded-floor real RAM} (\cref{sec:machine}) separates real data from the integer words used for addressing. In one step, $\flR$ maps $z\in[0,R)$ to the word $\floor z$. Its optimal worst-case time on unsorted inputs is
\begin{equation}\label{eq:tradeoff-intro}
  T_{\mathcal C}(D,R)=\Theta_{\mathcal C}\!\left(D\ceil{\log_R D}\right)
  \qquad (2\le R\le D).
\end{equation}
At $R=D$, our algorithm uses at most $D$ floor calls in total under either gain convention. For each fixed $\mathcal C\ne\{-a,+a\}$ we construct a distribution on unit vectors for which the leading constant is tight. Any deterministic solver exact on the sphere with expected time at most $C_0D$ needs at least $D-O_{\mathcal C,C_0}(D/\log D)$ calls on average for fixed $C_0>0$ (\cref{thm:floor-tradeoff,cor:asym-dichotomy}).

\begin{table}[!htbp]
\centering
\caption{Deterministic worst-case time bounds for unsorted inputs in $\R^D$. Except in the variable-bit row, $\mathcal C$ is fixed and differs from $\{-a,+a\}$. Here $N$ counts nonzero coordinates and $E=N(2^{b-1}-1)$ counts positive-scale crossings.}
\label{tab:summary}
\footnotesize
\setlength{\tabcolsep}{5pt}
\begin{tabular}{@{}>{\raggedright\arraybackslash}p{2.75cm}>{\raggedright\arraybackslash}p{4.75cm}>{\raggedright\arraybackslash}p{4.15cm}>{\raggedright\arraybackslash}p{3.45cm}@{}}
\toprule
Model & Regime & Worst-case time & Reference \\
\midrule
Unrestricted floor & Fixed codebook (direct bucketing) & $\Theta_{\mathcal C}(D)$ ($O_{\mathcal C}(D)$ space) & \cref{thm:direct,prop:reads} \\
\addlinespace[2pt]
Unrestricted floor & Variable-bit symmetric uniform grid ($b\ge 2$) & $O(D+E)$ ($O(D)$ space)\textsuperscript{*} & \cref{cor:linear-space} \\
\addlinespace[2pt]
ACT & Fixed codebook, even for one gain ($D\ge 2$) & $\Theta_{\mathcal C}(D\log D)$ & \cref{thm:act-lb,cor:asym-dichotomy} \\
\addlinespace[2pt]
Bounded floor & Fixed codebook, $2\le R\le D$ & $\Theta_{\mathcal C}(D\ceil{\log_R D})$ & \cref{thm:bounded,cor:asym-dichotomy} \\
\bottomrule
\end{tabular}
\par\smallskip
{\footnotesize\textsuperscript{*}The constants are independent of $b$. The two-pass algorithm of \cref{thm:rabitq} uses $O(D+E)$ space.}
\end{table}

\subsection{Technical Overview}
\label{sec:overview}

The ternary scan skipped the second prefix without scoring it. This works even when a coordinate crosses several unevenly spaced midpoints.
Consecutive crossings can be arbitrarily close, but the score at an optimum between them must be at least as high as both neighboring scores after refitting.
If the optimum improves on zero gain, these two comparisons yield a width bound computable in advance (\cref{lem:separation}).

We choose the bucket width to separate the crossings that enter and leave any such optimum. Scoring the endpoints and the state after each occupied bucket then suffices (\cref{sec:direct-sub}).
When buckets far outnumber crossings, two counting sorts let us skip empty buckets. On symmetric uniform grids we can also scan one block of $O(D)$ crossings at a time. Within each block, large jumps let us stop subdividing buckets early enough to keep the total time at $O(D+E)$ (\cref{sec:uniform-rabitq}).
All crossings of a coordinate share the denominator $\abs{y_i}$. With bounded floor we extract digits of its scaled reciprocal once and reuse them across midpoints. The gap bound ensures that sorting by the approximate scales preserves an optimal prefix. For signed gains, $y$ and $-y$ share the same digits (\cref{sec:reuse,sec:asym-dichotomy}).

For the lower bound, first consider a symmetric codebook with at least two magnitudes. On a positive input $x$, the best fit to a constant positive codeword replaces each coordinate by the mean. Its error depends only on the sum and norm of $x$. One rounding pass at an optimal gain gives the minimum error, so we can test whether the constant codeword attains it.

We choose the sum and norm so that exactly the $D!$ permutations of one vector pass this test (\cref{sec:constant,sec:act}).
All can share one optimal gain. By Ben-Or's component bound~\cite{BenOr1983}, recognizing these isolated points requires ACT height $\Omega(D\log D)$. Since the test adds only linear work, the same bound holds for computing one gain.
Counting the possible integer outcomes of each floor call along a path gives the dependence on $R$ (\cref{sec:pathcount}). \Cref{sec:asym-dichotomy} extends the bounds to general codebooks.

\section{The Quantization Problem and the Gap Around an Optimum}
\label{sec:models}

\subsection{Objective and Output Conventions}

Let $\mathcal C = \{\beta_0 < \beta_1 < \dots < \beta_{K-1}\} \subset \R$ ($K \ge 2$) be a finite real scalar codebook.
Given an unsorted vector $y \in \R^D$ ($D \ge 1$), we seek to minimize
\begin{equation}
  \label{eq:mse}
  \min_{\alpha \ge 0,\; \hat{c} \in \mathcal C^D} \norm{y - \alpha \hat{c}}_2^2
  = \min_{\alpha \ge 0,\; \hat{c} \in \mathcal C^D} \left(\norm{y}_2^2 - 2\alpha y^\top \hat{c} + \alpha^2 \norm{\hat{c}}_2^2\right).
\end{equation}
For each codeword $\hat c$, write $A=y^\top\hat c$ and $B=\norm{\hat c}_2^2$. For $B>0$, the best nonnegative gain is $\max(A,0)/B$. Substitution into~\eqref{eq:mse} gives a reduction of $F(\hat c)^2$ in squared error, where we define the \emph{score} and its optimum by
\[
  F(\hat c)=
  \begin{cases}
    \max(A,0)/\sqrt B, & B>0,\\
    0, & B=0,
  \end{cases}
  \qquad F_*=\max_{\hat c\in\mathcal C^D}F(\hat c).
\]
Thus the minimum error is $\norm y_2^2-F_*^2$. We compare squared scores by exact cross-multiplication when both denominators are positive.

For signed gains and $B>0$, the optimal gain is $A/B$ and the score is $\abs A/\sqrt B$. The score remains zero for $B=0$. We solve the nonnegative problem on $y$ and $-y$ and keep the better result, negating the gain and rounding scale if $-y$ wins. If $y=0$, gain zero with any codeword gives zero error in $O(D)$ time. Assume $y\ne0$ below.

\paragraph{Output conventions.}
A solver may return an optimal codeword, an optimal gain, or the minimum squared error. Our lower bounds hold even if we ask only for a \emph{rounding scale} $t$. When $F_*>0$, a scale $t$ is valid if we can obtain an optimal solution by rounding each coordinate of $ty$ to a nearest level and refitting the gain. At ties, one such rounding suffices. We require $t>0$ for nonnegative gains and $t\ne0$ for signed gains. No scale is required when zero gain is optimal.

Our algorithms recover the \emph{canonical scale} $t_*=1/\alpha_*=B^*/A^*$ from an optimal pair $(A^*,B^*)$ when $F_*>0$. In the ternary example of \cref{sec:intro}, $y=(10,27,1,11)$ and the optimal gain $\alpha_*=16$ gives $t_*=1/16$. Throughout the interval $1/20<t<1/2$, the third coordinate of $ty$ lies below the midpoint $1/2$ and the other three lie above it. Every scale in this interval therefore selects the same optimal codeword $\hat c^*=(1,1,0,1)$.

\subsection{Scale-Path Crossings and Optimal-Interval Separation}
\label{sec:scale-prelim}

Consider one run with nonnegative gains. For fixed $\alpha=1/t>0$, we minimize~\eqref{eq:mse} by rounding each $ty_i$ to its nearest level. As $t$ grows from $0^+$ to infinity, the pair $(A,B)$ traces a path from $(A_0,B_0)$ to $(A_f,B_f)$. Each coordinate starts at a level of least magnitude. Nonzero coordinates break initial ties toward their sign, then move right to $\beta_{K-1}$ if positive or left to $\beta_0$ if negative. Zero coordinates stay at any one level of least magnitude. Thus $A_f=\max_{\hat c\in\mathcal C^D}y^\top\hat c$.

For $1\le j<K$, coordinate $i$ crosses the midpoint $h_j=(\beta_{j-1}+\beta_j)/2$ exactly when $y_i h_j>0$. For example, with $\{-2,1\}$ all coordinates start at $1$, and only negative inputs cross the midpoint $-1/2$. In either direction, every crossing moves to a level of strictly larger magnitude. At $\tau_{ij}=h_j/y_i$ the increments are
\begin{equation}
  \label{eq:transition}
  \Delta A_{ij}=\abs{y_i}(\beta_j-\beta_{j-1})>0,\qquad
  \Delta B_{ij}=\abs{\beta_j^2-\beta_{j-1}^2}=2\tau_{ij}\Delta A_{ij}>0.
\end{equation}
Let $E$ count the crossings and $P=B_f-B_0$. For $P>0$, each jump in $B$ is at least $\gamma=\min_{h_j\ne0}\abs{\beta_j^2-\beta_{j-1}^2}$. Summing over crossings at the same scale $\tau_e$ gives $\Delta B_e=2\tau_e\Delta A_e$, the discrete analogue of the boundary-mass identity in Tepper et al.~\cite[pp.~11--12]{TepperEtAl2026}.

Earlier sweeps search among nearest-level roundings~\cite{RyanCollingsClarkson2007,Idelbayev2021}. The canonical scale $B^*/A^*$ yields an optimal rounding on uniform grids~\cite[Lemma~3.1 and Appendix~A]{GaoEtAl2025} and on symmetric codebooks without zero~\cite[Lemma~2]{TepperEtAl2026}. The next two lemmas cover arbitrary finite codebooks (\cref{app:geometry}).

\begin{lemma}[Canonical scale and uniqueness on nonzero coordinates]
\label{lem:notie}
For nonnegative gains, suppose $F_*>0$. Fix an optimal codeword $\hat c^*$ and put $L=\max_{\beta\in\mathcal C}\abs\beta$. Then $0<t_*=B^*/A^*\le DL^2/A_f$. Every nearest-level rounding of $t_*y$ gives the same pair $(A^*,B^*)$ as $\hat c^*$. If $y_i\ne0$, then $\hat c_i^*$ is the unique nearest level. If $y_i=0$, all nearest levels have the same magnitude. Thus the path visits $(A^*,B^*)$.
\end{lemma}

A tie can matter at other scales. In the ternary example, $t=1/20$ puts the first coordinate exactly halfway between $0$ and $1$. The two choices give squared errors of $229$ and $183$ after refitting. Even if several coordinates tie, we need only two roundings $\hat c^-(t)$ and $\hat c^+(t)$, resolving all ties toward smaller and larger magnitude, respectively. Equal magnitudes give the same pair. In the $(B,A)$-plane all tied choices lie on the chord between these two points (\cref{fig:ba-geometry}a).

\begin{lemma}[Collinearity under simultaneous ties]
\label{lem:collinear}
Fix $t>0$. For nonnegative gains, every nearest-level rounding $\hat c$ of $ty$ satisfies
$F(\hat c)\le\max\bigl(F(\hat c^-(t)),F(\hat c^+(t))\bigr)$.
\end{lemma}

By~\eqref{eq:transition}, each jump at scale $\tau$ has slope $\Delta A/\Delta B=1/(2\tau)$ in the $(B,A)$-plane. Suppose the path enters an optimal interior state of score $C=A/\sqrt B>0$ at $\tau_-$ and leaves it at $\tau_+$. Both neighbors lie on or below the curve $A=C\sqrt B$, whose tangent at $(B,A)$ has slope $1/(2t_*)$ (\cref{fig:ba-geometry}b). Strict concavity makes the entering chord steeper and the leaving chord flatter than the tangent. The minimum jump $\gamma$ in $B$ gives a quantitative gap between $\tau_-$ and $\tau_+$.
\begin{figure}[H]
\centering
\begin{tikzpicture}[font=\footnotesize]
  \begin{scope}[x=1.20cm,y=1.25cm]
    \node[ink,anchor=south] at (2.5,2.82) {\textbf{(a)} Simultaneous ties (\cref{lem:collinear})};
    \draw[ink,->] (0,0)--(5.05,0) node[right] {$B$};
    \draw[ink,->] (0,0)--(0,2.45) node[above] {$A$};
    \draw[accent,line width=1.15pt,domain=0:4.75,samples=80] plot (\x,{sqrt(\x)});
    \node[accent,above left] at (4.75,2.18) {$A = C\sqrt{B}$};
    \draw[highlight,densely dashed,line width=1.1pt] (0.25,0.50)--(4.00,2.00);
    \fill[ink] (0.25,0.50) circle (2.1pt);
    \fill[ink] (4.00,2.00) circle (2.1pt);
    \fill[highlight] (1.50,1.00) circle (1.9pt);
    \fill[highlight] (2.75,1.50) circle (1.9pt);
    \node[ink,below right] at (0.28,0.48) {$\hat c^-(t)$};
    \node[ink,below right] at (3.98,1.96) {$\hat c^+(t)$};
    \node[highlight,below right] at (2.05,1.20) {slope $\tfrac{1}{2t}$};
  \end{scope}

  \begin{scope}[xshift=7.85cm,x=1.20cm,y=1.25cm]
    \node[ink,anchor=south] at (2.6,2.82) {\textbf{(b)} Local optimum separation (\cref{lem:separation})};
    \draw[ink,->] (0,0)--(5.15,0) node[right] {$B$};
    \draw[ink,->] (0,0)--(0,2.45) node[above] {$A$};
    \draw[rulegray,densely dashed] (0.49,0.34)--(0.49,-0.32);
    \draw[rulegray,densely dashed] (1.69,1.30)--(1.69,-0.32);
    \draw[rulegray,densely dashed] (4.29,1.56)--(4.29,-0.32);
    \draw[muted,<->,>=Stealth] (0.49,-0.24)--(1.69,-0.24) node[midway,below] {$\ge \gamma$};
    \draw[muted,<->,>=Stealth] (1.69,-0.24)--(4.29,-0.24) node[midway,below] {$\ge \gamma$};
    \draw[accent,line width=1.15pt,domain=0:4.90,samples=80] plot (\x,{sqrt(\x)});
    \node[accent,above] at (4.55,2.16) {$A = C\sqrt{B}$};
    \draw[muted,densely dotted,line width=1.0pt] (0.35,0.785)--(4.10,2.227);
    \node[muted,above left] at (1.58,1.32) {tangent $\tfrac{1}{2t_*}$};
    \draw[highlight,line width=1.1pt] (0.49,0.34)--(1.69,1.30)--(4.29,1.56);
    \node[highlight,right] at (1.10,0.72) {$\tfrac{1}{2\tau_-}$};
    \node[highlight,below] at (3.00,1.40) {$\tfrac{1}{2\tau_+}$};
    \fill[ink] (0.49,0.34) circle (2.1pt);
    \fill[accent] (1.69,1.30) circle (2.3pt);
    \fill[ink] (4.29,1.56) circle (2.1pt);
    \node[ink,right] at (0.54,0.22) {$(B_-,A_-)$};
    \node[accent,right] at (1.74,1.14) {$(B,A)$};
    \node[ink,below right] at (4.26,1.54) {$(B_+,A_+)$};
  \end{scope}
\end{tikzpicture}
\caption{\textbf{(a)} All tied roundings lie on the chord of slope $1/(2t)$ joining $\hat c^\pm(t)$. The better endpoint score $C$ bounds every interior score. \textbf{(b)} At a local optimum, the entering chord is steeper than the tangent and the leaving chord flatter. The minimum jump $\gamma$ in $B$ bounds the gap between the two crossing scales.}
\label{fig:ba-geometry}
\end{figure}
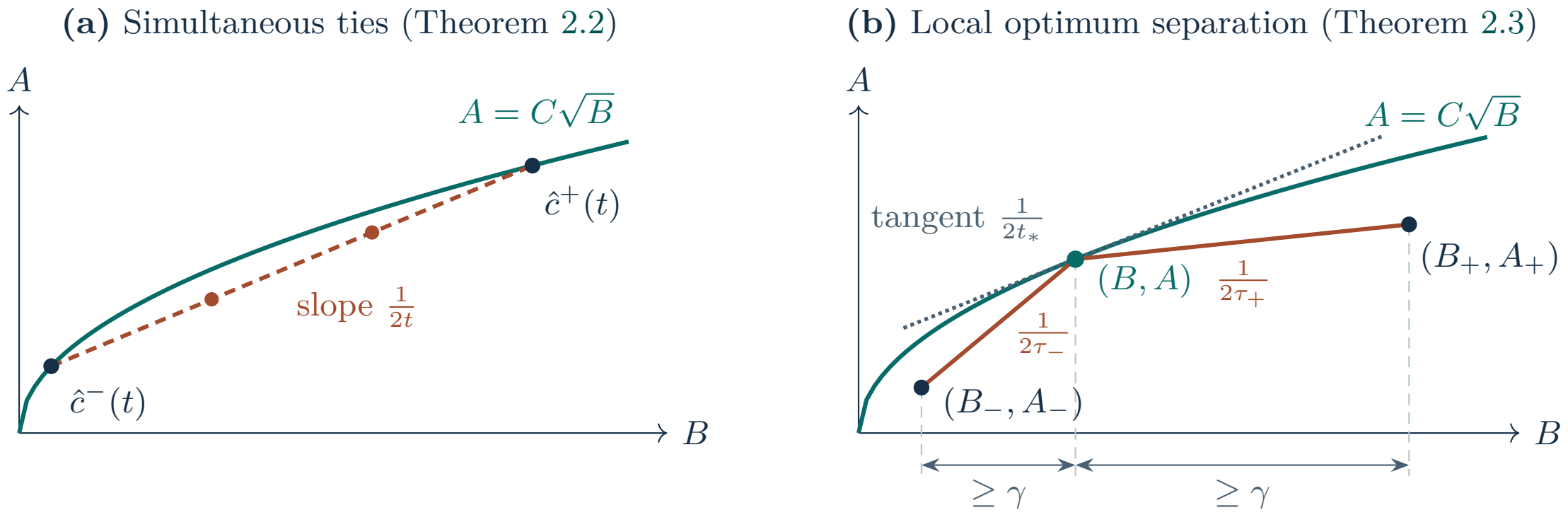
\begin{lemma}[Optimal-interval separation]
\label{lem:separation}
Consider a sequence of crossings grouped in increasing scale order, with $\Delta A_e > 0$, $\Delta B_e = 2\tau_e \Delta A_e$, and $\Delta B_e \ge \gamma > 0$, running from $(A_0, B_0)$ with $B_0 \ge 0$ to $(A_f, B_f)$ with $P = B_f - B_0 > 0$.
Let $(A, B)$ be an interior state entered at $\tau_-$ and left at $\tau_+ > \tau_-$, with immediate neighbors $(A_\pm, B_\pm)$.
Assume $C = A/\sqrt{B} > 0$ satisfies $A_\pm \le C\sqrt{B_\pm}$, and set $t_* = B/A$ and $z(t) = A_f t - B_0$.
The following bounds hold.
\begin{enumerate}
  \item $\tau_- \le \dfrac{\sqrt{B} + \sqrt{B-\gamma}}{2C} < t_* < \dfrac{\sqrt{B+\gamma} + \sqrt{B}}{2C} \le \tau_+$;
  \item $\tau_+ - \tau_- > \dfrac{\gamma}{2A} \ge \dfrac{\gamma}{2A_f}$, and hence $z(\tau_+) - z(\tau_-) > \dfrac{\gamma}{2}$;
  \item $0 < z(t_*) < P$, and hence $z(\tau_-) < P$ and $z(\tau_+) > 0$.
\end{enumerate}
\end{lemma}
\filbreak
\begin{proof}[Proof of \cref{lem:separation}]
In \cref{fig:ba-geometry}b the neighbors lie on or below $A=C\sqrt B$.
For the entering and leaving groups, respectively,
\[
 A-A_-\ge C(\sqrt B-\sqrt{B_-}),\qquad
 A_+-A\le C(\sqrt{B_+}-\sqrt B).
\]
Substitute $\Delta A=\Delta B/(2\tau)$ from~\eqref{eq:transition} and cancel the positive differences of square roots.
This gives $2C\tau_-\le\sqrt B+\sqrt{B_-}$ and $2C\tau_+\ge\sqrt{B_+}+\sqrt B$.
Each group changes $B$ by at least $\gamma$, which together with $t_*=\sqrt B/C$ proves (1).
Subtracting and rationalizing yields
\[
  \tau_+-\tau_-\ \ge\
  \frac{\gamma}{C(\sqrt{B+\gamma}+\sqrt{B-\gamma})}
  \ >\ \frac{\gamma}{2A}\ \ge\ \frac{\gamma}{2A_f}.
\]
The strict inequality follows from strict concavity of the square root on $[0,\infty)$, including $B=\gamma$, and multiplying by $A_f$ proves the bound in $z$.

Finally, $A_ft_*>At_*=B>B_0$, while every suffix crossing satisfies $\tau_e\ge\tau_+>t_*$ and hence $t_*\Delta A_e<\Delta B_e/2$.
Summing over the nonempty suffix gives $A_ft_*<B+(B_f-B)/2<B_f$, which yields (3) by monotonicity of $z$.
\end{proof}

Earlier scale bounds narrow the search range~\cite{GaoEtAl2025,LinWan2026}. In \cref{lem:separation}, part~(2) gives a safe bucket width of $\gamma/2$ on the $z$-axis before the optimum is known, and part~(3) limits subdivision to $0\le z<P$.

\section{Exact Algorithms with Floor}
\label{sec:direct}

With unit-cost floor on nonnegative reals and unit-cost array indexing (\cref{sec:machine}), we can scan the bucket array directly or group crossings by index to skip empty buckets. \Cref{sec:reuse} shows how to preserve an optimal prefix when the indices exceed the range of a single floor call.

\subsection{Direct Bucketing with Unrestricted Floor}
\label{sec:direct-sub}

\begin{figure}[!htbp]
\centering
\begin{tikzpicture}[x=1.05cm,y=0.92cm,font=\footnotesize]
  \fill[black!4] (-2.2,0) rectangle (0,0.82);
  \fill[tint] (0,0) rectangle (6.4,0.82);
  \fill[black!4] (6.4,0) rectangle (8.4,0.82);
  \foreach \k in {0,1,...,8}{
    \draw[rulegray,line width=0.6pt] (\k*0.8,0)--(\k*0.8,0.82);
  }
  \draw[ink,line width=0.8pt] (0,0)--(0,0.95);
  \draw[ink,line width=0.8pt] (6.4,0)--(6.4,0.95);
  \draw[accent,line width=1.15pt] (3.20,0)--(3.20,0.96);
  \draw[accent,->,>=Stealth,line width=0.7pt] (2.15,1.18) -- (3.15,0.93);
  \node[above,accent] at (2.10,1.12) {Score here};
  \node[muted] at (-1.1,0.43) {$\Lout$ ($z<0$)};
  \node[muted] at (7.4,0.43) {$\Rout$ ($z\ge P$)};
  \foreach \k in {0,1,...,7}{
    \node[muted] at (\k*0.8+0.4,0.43) {$\k$};
  }
  \draw[rulegray,densely dashed] (2.58,0)--(2.58,-0.84);
  \draw[rulegray,densely dashed] (3.82,0)--(3.82,-0.84);
  \draw[rulegray] (4.8,-0.28)--(4.8,-0.48);
  \draw[rulegray] (5.6,-0.28)--(5.6,-0.48);
  \draw[accent,line width=2.0pt] (2.58,0)--(3.82,0);
  \fill[accent] (2.58,0) circle (2.2pt);
  \draw[accent,fill=white,line width=1.1pt] (3.82,0) circle (2.1pt);
  \node[below left,accent] at (2.56,-0.06) {$z(\tau_-)$};
  \node[below right,accent] at (3.84,-0.06) {$z(\tau_+)$};
  \draw[highlight,line width=1.1pt] (3.52,0.16)--(3.52,-0.12);
  \draw[highlight,densely dashed,line width=0.7pt] (3.52,0.16)--(3.52,0.96);
  \node[above right,highlight] at (3.44,0.94) {$z(t_*)$};
  \draw[ink,->] (-2.45,0)--(8.85,0) node[right] {$z(t) = A_f t - B_0$};
  \node[above,ink] at (0,0.93) {$0$};
  \node[above,ink] at (6.4,0.93) {$P$};
  \draw[muted,<->,>=Stealth] (4.8,-0.38)--(5.6,-0.38) node[midway,below] {$\gamma/2$};
  \draw[accent,<->,>=Stealth] (2.58,-0.76)--(3.82,-0.76) node[midway,below] {$>\gamma/2$};
\end{tikzpicture}
\caption{The crossings that enter and leave an optimal state fall in buckets 3 and 4. Scoring after bucket 3 recovers $(A^*,B^*)$ and hence the canonical scale $t_*$.}
\label{fig:direct-buckets}
\end{figure}
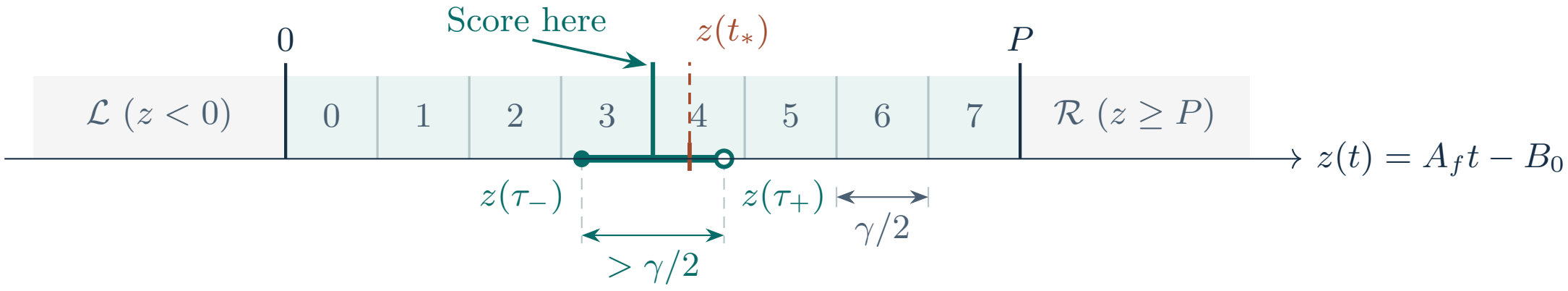

To choose the bucket width before seeing an optimum, rescale the path by $z(t)=A_ft-B_0$. For $A_f>0$ and $P>0$, the crossings around an interior optimum are then more than $\gamma/2$ apart (\cref{lem:separation}). Cover $[0,P)$ with $H=\ceil{2P/\gamma}$ buckets of width $\gamma/2$, shortening the last if needed. Put a crossing with $z_{ij}=z(\tau_{ij})$ in $\Lout$ if $z_{ij}<0$, in $\Rout$ if $z_{ij}\ge P$, and otherwise in bucket
\begin{equation}
  \label{eq:direct-bucket}
  \bin_{ij}=\left\lfloor\frac{2z_{ij}}{\gamma}\right\rfloor
          =\left\lfloor\frac{2}{\gamma}\left(A_f\frac{h_j}{y_i}-B_0\right)\right\rfloor
          \in\{0,\dots,H-1\}.
\end{equation}
We score the initial state and the state reached after adding all the increments in each occupied bucket (\cref{fig:direct-buckets}, \eqref{eq:transition}). Set $H=0$ if \cref{alg:direct} returns before allocating buckets.

\begin{algorithm}[H]
\caption{Direct bucketing with unrestricted floor}
\label{alg:direct}
\small
\begin{algorithmic}[1]
\Require Unsorted $y\in\R^D$ and sorted codebook $\mathcal C=\{\beta_0<\dots<\beta_{K-1}\}$.
\Ensure An optimal codeword and nonnegative gain.
\State Compute $(A_0,B_0)$, $(A_f,B_f)$ and $P=B_f-B_0$.
\State \textbf{if} $A_f\le0$ \textbf{return} gain zero and any codeword.
\State \textbf{if} $P=0$ \textbf{return} gain $A_0/B_0$ and the initial codeword.
\State Set $\gamma\gets\min_{h_j\ne0}\abs{\beta_j^2-\beta_{j-1}^2}$ and $H\gets\ceil{2P/\gamma}$.
\State Initialize $\Lout$, $\Rout$ and $\mathrm{bucket}[0\dots H-1]$ to $(0,0)$.
\ForAll{nonzero $y_i$ and midpoints $h_j$ of the same sign}
  \State $z\gets A_f h_j/y_i-B_0$
  \State Add $(\Delta A_{ij},\Delta B_{ij})$ to $\Lout$ if $z<0$, to $\Rout$ if $z\ge P$, and to $\mathrm{bucket}[\floor{2z/\gamma}]$ otherwise.
\EndFor
\State $(A,B)\gets(A_0,B_0)$ and $(A^*,B^*)\gets(A,B)$.
\ForAll{nonempty buckets $g$ in order $\Lout,\mathrm{bucket}[0],\dots,\mathrm{bucket}[H-1],\Rout$}
  \State $(A,B)\gets(A,B)+g$
  \State \textbf{if} $\max(A,0)^2/B$ (zero for $B=0$) exceeds the best squared score \textbf{then} $(A^*,B^*)\gets(A,B)$.
\EndFor
\State $t_*\gets B^*/A^*$. \textbf{Return} gain $1/t_*$ and a nearest-level rounding of $t_*y$ to $\mathcal C^D$.
\end{algorithmic}
\end{algorithm}

\begin{theorem}[Direct bucketing for arbitrary codebooks]
\label{thm:direct}
On a real RAM with unrestricted floor, \cref{alg:direct} solves~\eqref{eq:mse} exactly for any sorted $K$-level codebook in $O(D+K+E+H)$ time and $O(D+K+H)$ extra space. Sorting the levels if needed adds $O(K\log K)$ time. For signed gains, keep the better of the runs on $y$ and $-y$ (\cref{sec:models}). Their times add and they share $O(D+K+\max\{H(y),H(-y)\})$ extra space. For fixed $\mathcal C$, both conventions take $\Theta_{\mathcal C}(D)$ time and $O_{\mathcal C}(D)$ extra space.
\end{theorem}

\begin{proof}
Since $A_f$ is the largest possible dot product, $A_f\le0$ gives $F_*=0$. Otherwise $F_*>0$ and the path contains an optimal pair by \cref{lem:notie}. If $P=0$, this is the initial pair, with $A_0=A_f>0$ and hence $B_0>0$.

For $A_f>0$ and $P>0$, the scan scores both endpoints. At an interior optimum, $A_\pm\le\max(A_\pm,0)\le F_*\sqrt{B_\pm}$, so \cref{lem:separation} gives $z(\tau_-)<P$, $z(\tau_+)>0$ and $z(\tau_+)-z(\tau_-)>\gamma/2$. These bounds put the two crossings in distinct buckets. Since bucket indices are nondecreasing in $t$, scoring after the entire entering bucket captures the optimum. Rounding at $t_*=B^*/A^*$ recovers an optimal codeword.

One pass over the levels finds the starting levels, computes $\gamma$ when needed and splits the midpoints by sign. For each nonzero coordinate, we scan the midpoints of its sign to fill the buckets. To recover the codeword, we start at the initial level and retrace the same list up to $t_*$. Both passes together take $O(D+E)$ time. The bucket array costs $O(H)$ time and space. For fixed $\mathcal C$, $E\le D(K-1)$ and $P\le D\max_j\beta_j^2$ give the linear bounds. Writing the codeword takes $\Omega(D)$ time. For scale output alone, see \cref{prop:reads}.
\end{proof}

For the ternary codebook $\{0,\pm1\}$ of \cref{sec:intro}, each nonzero coordinate crosses just one midpoint. With $S=\sum_i\abs{y_i}$ and $N$ nonzero coordinates, $A_f=S$, $B_0=0$, $P=N$ and $\gamma=1$. Thus $H=2N$ and each crossing has $z=S/(2\abs{y_i})\ge1/2$. Both $\Lout$ and bucket zero are empty. We put the crossing in $\Rout$ if $\abs{y_i}\le S/(2N)$ and in bucket $\floor{S/\abs{y_i}}$ otherwise. Each bucket needs only the count and sum of its input magnitudes.

\subsection{Reducing the Cost of Empty Buckets}
\label{sec:uniform-rabitq}

The ternary example uses two bucket slots per crossing. In general, for $E>0$ the minimum jump $\gamma$ in $B$ can be far below the mean $P/E$, leaving most of the $H=\ceil{2P/\gamma}$ slots empty. At most $E$ slots are occupied. To visit them in order, imagine arranging the slots in a table with at most $E$ rows. We use the row and column indices as keys without allocating the table.

\filbreak
\paragraph{Two-pass grouping for arbitrary codebooks.}
For $H>0$, sum the updates to each outer bucket directly. For an inner crossing, let $\tilde z=2z/\gamma\in[0,H)$ and compute the row length $s$, row $q$ and column $r$ by
\[
 s=\ceil{H/E}=\left\lceil\frac{2P}{\gamma E}\right\rceil,\qquad
 q=\floor{\tilde z/s},\qquad r=\floor{\tilde z-sq}.
\]
Since $H\le Es$, the quotient satisfies $0\le q<E$. Also $r=\floor{\tilde z}-sq$ lies in $\{0,\ldots,s-1\}$. Stable counting sorts by $r$ and then by $q$ therefore put the records in order of $\floor{\tilde z}=sq+r$. Each run of equal keys is one bucket of~\eqref{eq:direct-bucket}. Summing its increments before scoring reproduces the scan of \cref{alg:direct} between $\Lout$ and $\Rout$.

Grouping takes $O(E+s)$ time and space, hence $O(D+K+E+s)$ overall for sorted levels, with $s=0$ if $H=0$.

FP4 E2M1 has magnitudes $0,\tfrac12,1,\tfrac32,2,3,4,6$~\cite[Section~3.2]{LinWan2026}. With $N>0$ nonzero coordinates, $E=7N$, $P=36N$ and $\gamma=1/4$. A dense scan visits $288N$ slots. Since $s=\ceil{288/7}=42$, the two passes share a count array of size $\max(42,7N)$.

\paragraph{Symmetric codebooks and uniform grids.}
Even equally spaced levels can produce very uneven jumps in $B$, since $B$ sums their squares. Write a symmetric codebook as $\mathcal C=\pm\M$ with $\M=\{a_0,\ldots,a_m\}$ and $0\le a_0<\dots<a_m=L$. Aligning signs with $y$ maximizes the dot product at fixed magnitudes $c\in\M^D$, so $A=x^\top c$ and $B=\norm c_2^2$ for $x_i=\abs{y_i}$. For $m=0$, sign alignment alone suffices and takes linear time without floor.

For $m\ge1$, write $d_j=a_j-a_{j-1}$, $h_j=(a_{j-1}+a_j)/2$ and $p_j=a_j^2-a_{j-1}^2=2h_jd_j$ for $1\le j\le m$. Each $x_i>0$ crosses all $m$ midpoints at $\tau_{ij}=h_j/x_i$ with increments $(d_jx_i,p_j)$. The magnitude roundings $c^\pm(t)$ of $tx$ break ties upward ($+$) or downward ($-$).
With $N>0$ nonzero coordinates and $S=\sum_i x_i$, $E=Nm$, $A_0=a_0S$, $A_f=LS$, $B_0=Da_0^2$ and $P=N(L^2-a_0^2)$. The ratio of the mean jump in $B$ to the smallest is $\rho=(L^2-a_0^2)/(m\gamma)\ge1$. As $H=\ceil{2E\rho}$, $s=\ceil{2\rho}$ and $K\le2(m+1)=O(E)$, grouping reduces the time bound from $O(D+E\rho)$ to $O(D+E+\rho)$.

The $2^b$-level grid $\{\pm1,\pm3,\ldots,\pm(2^b-1)\}$ ($b\ge2$) occurs up to scale in multi-bit RaBitQ~\cite[Algorithm~1]{GaoEtAl2025} and noncoherent detection of real $2^b$-PAM signals~\cite{RyanCollingsClarkson2007}. Absorbing the spacing into the gain gives the unit-spaced \emph{mid-riser} grid $a_j=j+\tfrac12$ for $0\le j\le m=2^{b-1}-1$. Now $L=m+\tfrac12$, $h_j=j$, $d_j=1$ and $p_j=2j$, so $\gamma=2$, $B_0=D/4$, $A_f=LS$ and $P=H=E(m+1)$. Thus $s=m+1=2^{b-1}$ and each inner bucket has index
\[
  \bin_{ij} = \floor{(m+\tfrac12)Sj/x_i - D/4} = (m+1)q+r.
\]
At $b=8$ and $N=D=960$, the dense scan visits $15{,}605{,}760$ slots for $121{,}920$ crossings. The two key ranges have sizes $128$ and $121{,}920$ (\cref{alg:rabitq} and \cref{fig:rabitq-grid} in \cref{app:alg-proofs}).

\begin{algorithm}[H]
\caption{Two-pass grouping for symmetric uniform grids ($b\ge2$, $m=2^{b-1}-1$)}
\label{alg:rabitq}
\small
\begin{algorithmic}[1]
\Require Unsorted $y \in \R^D \setminus \{0\}$; set $x_i = \abs{y_i}$, $S = \sum_i x_i$, $N = \abs{\{i : x_i > 0\}}$, $E = Nm$, $P = E(m+1)$.
\State Initialize outer aggregates $\Lout, \Rout \leftarrow (0,0)$ and an empty array $\mathcal{B}$ of capacity $E$ for inner crossings.
\ForAll{$i$ with $x_i > 0$ and $j \in \{1,\dots,m\}$}
  \State $z \leftarrow (m + \tfrac12) S j / x_i - D/4$
  \State \textbf{if} $z < 0$ \textbf{then} add $(x_i, 2j)$ to $\Lout$; \textbf{else if} $z \ge P$ \textbf{then} add $(x_i, 2j)$ to $\Rout$
  \State \textbf{else} $q \leftarrow \floor{z/(m+1)}$;\; $r \leftarrow \floor{z - (m+1)q}$;\; append $(q, r, x_i, 2j)$ to $\mathcal{B}$
\EndFor
\State Stable counting-sort $\mathcal{B}$ by $r \in \{0,\dots,m\}$, then by $q \in \{0,\dots,E-1\}$. \Comment{Count array size $\max(m+1, E)$}
\State Set $(A,B) \leftarrow (S/2, D/4)$ and $(A^*, B^*) \leftarrow (A,B)$, maximizing $A^2/B$ (via cross-multiplication).
\State Add $\Lout$ to $(A,B)$ and update best pair (if $\Lout$ nonempty).
\ForAll{maximal contiguous run of equal $(q,r)$ in $\mathcal{B}$}
  \State Add run's $(\sum \Delta A, \sum \Delta B)$ to $(A,B)$ and update best pair.
\EndFor
\State Add $\Rout$ to $(A,B)$ and update best pair (if $\Rout$ nonempty).
\State $t_* \leftarrow B^*/A^*$; for each $i$, set $c_i = \tfrac12$ if $x_i = 0$ else $\min(m, \floor{t_* x_i}) + \tfrac12$, and output $\hat{c}_i = \sigma_i c_i$ with $\sigma_i = \operatorname{sgn}(y_i)$ for $y_i \neq 0$ and arbitrary $\sigma_i \in \{-1,+1\}$ for $y_i = 0$.
\end{algorithmic}
\end{algorithm}
\filbreak
\begin{theorem}[Two-pass grouping for variable-bit symmetric uniform grids]
\label{thm:rabitq}
For $b\ge2$, let $m=2^{b-1}-1$ and $E=Nm$.
On the real RAM with unrestricted floor, \cref{alg:rabitq} solves exact single-gain quantization on the symmetric mid-riser grid in $O(D+E)$ time and extra space, with constants independent of $b$.
It uses two stable counting sorts with key bounds $m+1$ and $E$.
All sort keys and crossing-array indices lie in $\{0,\dots,\max(E,m)\}$.
\end{theorem}

\begin{proof}
Here $\tilde z=z$ and $s=m+1$, so $0\le q<E$ and $0\le r\le m$. The lexicographic order of $(q,r)$ agrees with the order of $(m+1)q+r$. Hence \cref{alg:rabitq} scores exactly the states visited by \cref{alg:direct}.

The crossing array $\mathcal{B}$ and the sort buffer each have capacity $E$. Both passes share a count array of size $\max(m+1,E)$. Since $m\le E$, the two passes and the scan take $O(E)$ time and space. At the canonical scale there are no magnitude ties, so $\min(m,\floor{t_*x_i})+\tfrac12$ recovers each magnitude in constant time. Reading the input and restoring the signed codeword cost $O(D)$.
\end{proof}

For dense inputs, the direct scan visits $\Theta(4^bD)$ slots, whereas the two passes process $\Theta(2^bD)$ crossings. The space needed to store those crossings still grows exponentially with the bit width.

\paragraph{Adaptive subdivision with linear workspace.}
To avoid storing all $E$ crossings, process one block of scales at a time. After scoring the initial and final states, we need only search $[B_0/A_f,B_f/A_f]$ by \cref{lem:separation}(3). Its length is $Nm(m+1)/(LS)$, so $O(m)$ blocks of length $N/(4S)$ suffice, with the last shortened as needed. Each $x_i>0$ contributes at most $1+Nx_i/(4S)$ crossings per block. Summing over these coordinates gives at most $5N/4$ records per block. Scanning all the fine buckets within each block would still cost $\Theta(H)$ in total.

The $j$th crossing increases $B$ by $2j$. Comparing an optimal codeword with its neighbors in coordinate $i$ gives a distance bound that retains this dependence on $j$. For every global optimum and every crossing,
\[
   \abs{t_*-\tau_{ij}}\ge \frac{j}{2LS}.
\]
In each block $(u,v]$, score $c^+(u)$ and distribute the crossings among at most $N$ buckets of width $1/(4S)$. Visit nonempty buckets from left to right. A single crossing with $j/(2LS)$ at least the bucket width excludes \emph{every} optimal canonical scale from the bucket interior. We can then apply all its updates together and score the resulting state. Otherwise bisect the bucket and visit its nonempty halves in order.

For instance, at $b=8$, a crossing with $j\ge64$ stops subdivision at the first level. Only indices $1$ through $63$ can reach the next level, then $1$ through $31$, and so on. In general, a crossing passed from depth $\ell$ to $\ell+1$ must have $j<L/2^{\ell+1}$. Each $(i,j)$ occurs in at most one block, so the total number of records processed is at most $E+\sum_{\ell\ge0}NL/2^{\ell+1}=E+NL=O(E)$. Setting up the blocks costs $O(Nm)$ in total, giving $O(D+E)$ time with $O(D)$ workspace (\cref{cor:linear-space}).

Two-pass grouping and adaptive subdivision both take $O(D+E)$ time in the worst case. The encoder labeled \emph{Ours} in \cref{app:bench} uses rounding residuals to prune intervals before enumerating crossings, then scans the remaining intervals at a fixed bucket width.

\subsection{Bounded-Floor Digit Reuse Across Midpoints}
\label{sec:reuse}

Fix an integer $2\le R\le D$ before reading the input (\cref{sec:machine}). For a fixed symmetric codebook $\mathcal C=\pm\M$ with $m\ge1$, one floor per crossing would cost $mD$ calls on an input with no zeros. Reusing digits across midpoints reduces this to at most $D$ calls when $R=D$. \Cref{cor:asym-dichotomy} extends the construction to general codebooks.

Put $U=DL/S$. Since $A_f=LS$, \cref{lem:notie} gives $t_*\le U$. The canonical scale avoids all crossings, so we can fix coordinates with $x_i=0$ or $\tau_{i1}\ge U$ at $a_0$. For every remaining coordinate, the normalized first crossing $r_i=\tau_{i1}/U=h_1/(Ux_i)\in(0,1)$ determines all the others by $\tau_{ij}=U(h_j/h_1)r_i$. A downward approximation to $r_i$ with error below $\gamma h_1/(2L^2 h_m D)$ keeps every key error below the gap $\gamma/(2LS)$ of \cref{lem:separation}(2).

Each call to $\flR$ has at most $R$ outcomes. We use $p=\ceil{\log_R D}$ digits to divide $[0,1)$ into at least $D$ cells. The first $p-1$ have radix $R$ and the last has radix $R_p=\ceil{D/R^{p-1}}\in\{2,\dots,R\}$, giving $D\le D'=R^{p-1}R_p<2D$. We refine each cell by a fixed number $q_0\ge0$ of binary digits with $2^{q_0}\ge 2L^2h_m/(\gamma h_1)$ and set
\[
  \widehat r_i=\frac{\floor{D'2^{q_0}r_i}}{D'2^{q_0}},
  \qquad \widehat\tau_{ij}=U(h_j/h_1)\widehat r_i
  \qquad (1\le j\le m),
\]
whose truncation error satisfies
\begin{equation}\label{eq:key-error}
  0\le \tau_{ij}-\widehat\tau_{ij}
   < \frac{U h_m}{h_1 D' 2^{q_0}}\le\frac{\gamma}{2LS}.
\end{equation}
For each retained coordinate we extract $p$ digits with $\flR$ and $q_0$ bits by comparison. Stable counting sorts order the coordinates by $\widehat r_i$. We merge the $m$ scaled lists as in Idelbayev et al.~\cite{Idelbayev2021}, breaking ties by smaller $j$ and then smaller $i$, and score prefixes with the original increments. See \cref{app:reuse-details} for the implementation and examples (\cref{alg:reuse}).

\begin{theorem}[Bounded-floor digit reuse]
\label{thm:reuse-ub}
For any fixed symmetric codebook $\mathcal C=\pm\M$ ($m\ge 1$) and integers $2\le R\le D$ with $p=\ceil{\log_R D}$, the shared-digit merge algorithm (\cref{alg:reuse} in \cref{app:reuse-details}) solves exact single-gain quantization on the bounded-floor real RAM in $O_{\M}(Dp)$ time and $O_{\M}(D)$ extra space using at most $Dp$ calls to $\flR$ (and at most $D$ calls when $R=D$).
\end{theorem}

\begin{proof}
Breaking ties by smaller $j$ preserves level order within each coordinate even when $\widehat r_i=0$. Intermediate prefixes need not lie on the exact scale path (\cref{ex:unreachable}), yet every prefix belongs to $\M^D$ and scores at most $F_*$.
At an interior optimum we retain every crossing up to $\tau_-$, each with key at most $\tau_-$. By~\eqref{eq:key-error} and \cref{lem:separation}, each later crossing that survives pruning has key greater than $\tau_+-\gamma/(2LS)>\tau_-$. Hence the optimal prefix survives intact.
The initial state is scored before the merge, and if the final state is optimal then every crossing precedes its canonical scale and survives pruning.
\Cref{lem:notie} recovers the optimal magnitude vector uniquely at $t_*=B^*/A^*$.
Each of the $p+q_0$ digit rounds costs $O(D+R)$, where $q_0$ depends only on $\M$, and merging and recovery take $O_{\M}(D)$ time and space.
Since at most $D$ coordinates are retained and only the $p$ radix rounds invoke $\flR$, the algorithm makes at most $Dp$ floor calls.
\end{proof}

\section{Matching Lower Bounds and Optimality}
\label{sec:bounded}

\Cref{thm:reuse-ub} gives an $O_{\M}(D\ceil{\log_R D})$ upper bound. We now prove a matching lower bound for every $2\le R\le D$, even when the only output is a single optimal gain.

\begin{theorem}[Optimal time for symmetric codebooks]\label{thm:bounded}
Fix $\M$ with $\abs{\M}\ge 2$. Uniformly for integers $2\le R\le D$ with $p=\ceil{\log_R D}$, the optimal deterministic worst-case time on the bounded-floor real RAM to return one rounding scale that selects an optimal codeword is
\[
  T_{\M}(D,R)=\Theta_{\M}(Dp).
\]
The upper bound uses $O_{\M}(D)$ extra space and at most $Dp$ calls to $\flR$.
The lower bound holds even on positive unit vectors, and both bounds also hold for returning an optimal gain, codeword, or exact minimum squared error.
\end{theorem}

The algorithm of \cref{thm:reuse-ub} gives the upper bound, since one pass converts $t_*$ into any of the other outputs. For the lower bound, counting distinct gains would miss the difficulty of the problem. All permutations of one input can share the same optimal gain.

On positive inputs with $\sum_i x_i=D$, the constant codeword $(L,\ldots,L)$ scores $\sqrt D$. Given an optimal gain or a valid scale, one rounding pass tests whether this codeword is optimal. We will choose the norm so that exactly $D!$ inputs pass the test.

\subsection{Constant-Magnitude Optimality Criterion}
\label{sec:constant}

Rescale $x\ge0$ so that $\sum_i x_i=D$, which leaves the maximizing codewords unchanged. Write $x_{(1)}\ge\cdots\ge x_{(D)}$ and $X_k=\sum_{i=1}^k x_{(i)}$. For ternary quantization, keeping just these $k$ coordinates gives the best squared score $X_k^2/k$ among all choices of size $k$. Keeping all $D$ is optimal exactly when $X_k\le\sqrt{Dk}$ for every $1\le k<D$~\cite{OLearyPeleg1983,BaranySimanyi2005}.

\begin{figure}[!htbp]
\centering
\begin{tikzpicture}[font=\footnotesize]
  \begin{scope}[x=3.55cm,y=3.25cm]
    \node[ink,anchor=south] at (0.5,1.22) {\textbf{(a)} Concave prefix envelope (\cref{thm:const-crit})};
    \draw[ink,->] (0,0)--(1.08,0) node[right] {$u/D$};
    \draw[ink,->] (0,0)--(0,1.06) node[above] {$X/D$};
    \fill[tint] plot[domain=0:1,samples=60] (\x,{sqrt(0.25+2*\x)-0.5}) -- (1,1) -- (0,0) -- cycle;
    \draw[accent,densely dashed,line width=1.0pt,domain=0:1,samples=80] plot (\x,{sqrt(\x)});
    \node[accent,above left] at (0.48,0.72) {$G_0(u)/D$};
    \draw[accent,line width=1.2pt,domain=0:1,samples=80] plot (\x,{sqrt(0.25+2*\x)-0.5});
    \draw[accent,line width=0.55pt] (0.60,0.7042)--(0.82,0.62);
    \node[accent,right] at (0.82,0.62) {$G_w(u)/D$};
    \draw[muted,densely dotted,line width=0.9pt] (0,0)--(1,1);
    \draw[highlight,line width=1.0pt] (0,0)--(0.2,0.26)--(0.4,0.48)--(0.6,0.67)--(0.8,0.84)--(1,1);
    \foreach \px/\py in {0.2/0.26,0.4/0.48,0.6/0.67,0.8/0.84}{
      \fill[highlight] (\px,\py) circle[radius=1.8pt];
    }
    \draw[highlight,line width=0.55pt] (0.40,0.48)--(0.56,0.30);
    \node[highlight,right] at (0.56,0.30) {feasible $X_k/D$};
    \foreach \px/\py in {0/0, 0.2/0.3062, 0.4/0.5247, 0.6/0.7042, 0.8/0.8601, 1/1}{
      \fill[ink] (\px,\py) circle[radius=1.9pt];
    }
    \node[below,muted] at (0,0) {$0$};
    \node[below,muted] at (1,0) {$1$};
    \node[left,muted] at (0,1) {$1$};
  \end{scope}

  \begin{scope}[xshift=10.35cm,yshift=1.62cm,x=0.96cm,y=0.96cm]
    \node[ink,anchor=south] at (0,2.44) {\textbf{(b)} $D=3$ sphere slice (\cref{lem:witness})};
    \fill[tint] (1.0635,1.0783)--(-1.0635,1.0783)--(-1.4656,0.3819)--(-0.4021,-1.4602)--(0.4021,-1.4602)--(1.4656,0.3819)--cycle;
    \draw[accent,line width=1.15pt] (1.0635,1.0783)--(-1.0635,1.0783)--(-1.4656,0.3819)--(-0.4021,-1.4602)--(0.4021,-1.4602)--(1.4656,0.3819)--cycle;
    \draw[highlight,line width=1.05pt] (0,0) circle (1.5145);
    \foreach \vx/\vy in {1.0635/1.0783, -1.0635/1.0783, -1.4656/0.3819, -0.4021/-1.4602, 0.4021/-1.4602, 1.4656/0.3819}{
      \fill[ink] (\vx,\vy) circle (2.1pt);
    }
    \fill[muted] (0,0) circle (1.5pt);
    \node[muted,below] at (0,-0.06) {$(1,1,1)$};
    \node[accent] at (0,0.52) {$F_*(x)=\sqrt{3}$};
    \node[ink,above right] at (1.05,1.08) {$(v_1,v_2,v_3)$};
    \node[ink,above left] at (-1.05,1.08) {$(v_2,v_1,v_3)$};
    \node[ink,right] at (1.50,0.38) {$(v_1,v_3,v_2)$};
    \node[ink,left] at (-1.50,0.38) {$(v_3,v_1,v_2)$};
    \node[ink,below right] at (0.36,-1.47) {$(v_2,v_3,v_1)$};
    \node[ink,below left] at (-0.36,-1.47) {$(v_3,v_2,v_1)$};
    \node[highlight,right] at (1.18,-1.05) {$\norm{x}_2 = \norm{v}_2$};
  \end{scope}
\end{tikzpicture}
\caption{From prefix bounds to isolated inputs, with $w=1/2$. \textbf{(a)} For $D=5$, the envelope bounds each sorted prefix sum, and its successive differences give the coordinates of $v$. \textbf{(b)} For $D=3$ on the plane $\sum_i x_i=3$, the feasible region is the convex hull of the permutations of $v$, which the sphere $\norm{x}_2=\norm{v}_2$ meets only at its six vertices.}
\label{fig:const-permutohedron}
\end{figure}
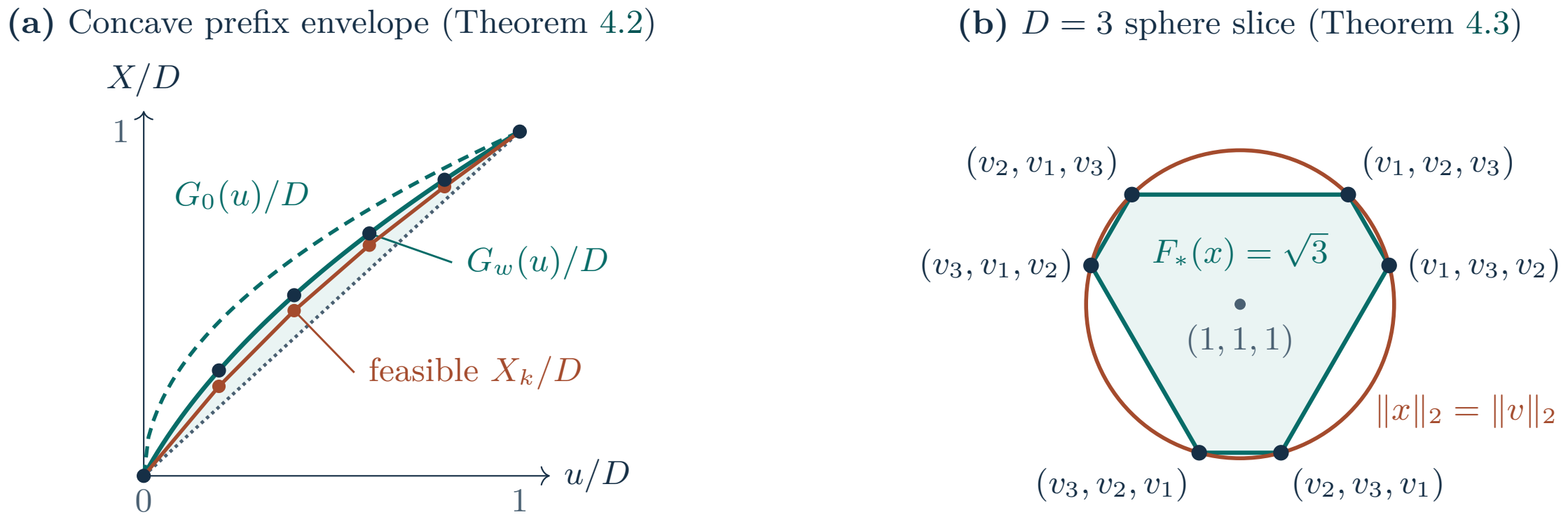

With more levels, every positive constant magnitude vector still scores $\sqrt D$. If any codeword scores higher, then so does one using only two adjacent levels. The most restrictive pair determines the envelope in \cref{fig:const-permutohedron}a. Define
\begin{equation}
  \label{eq:G-def}
  w_j=\frac{a_{j-1}}{a_j-a_{j-1}},\qquad w=\max_j w_j,\qquad
  G_\theta(u)=D\left(\sqrt{\theta^2+(2\theta+1)u/D}-\theta\right)
\end{equation}
for $\theta\ge0$, $0\le u\le D$. In particular $G_0(u)=\sqrt{Du}$. The successive differences $v_i=G_w(i)-G_w(i-1)$ give the coordinates of the vector whose permutations we will isolate.

\begin{theorem}[Constant-magnitude optimality criterion]
\label{thm:const-crit}
Fix any finite symmetric codebook with $m \ge 1$ (i.e., $\abs{\M} \ge 2$).
For every $x \in \R_{\ge 0}^D$ with $\sum_{i=1}^D x_i = D$,
\[
  F_*(x) = \sqrt{D} \quad \Longleftrightarrow \quad X_k \le G_w(k) \quad \text{for all } 1 \le k < D.
\]
\end{theorem}

\begin{proof}
Sort $x$ in nonincreasing order. Rearranging any $c\in\M^D$ in the same order cannot decrease $x^\top c$ and preserves its norm. Thus some codeword beats $\sqrt D$ exactly when some nonincreasing $c$ has
$\Phi(c)=(x^\top c)^2-D\norm c_2^2>0$.

Cut $c$ at a magnitude $a\in\M$ strictly between its smallest and largest entries. Form $c'$ and $c''$ by setting $c'_i=\min(c_i,a)$ and $c''_i=\max(c_i,a)$. Each pair $(c'_i,c''_i)$ is a reordering of $(c_i,a)$. Using $\sum_i x_i=D$ gives
\[
  \Phi(c')+\Phi(c'')-\Phi(c)
   =2(Da-x^\top c')(x^\top c''-Da)\ge0.
\]
If $\Phi(c)>0$, one piece still has positive $\Phi$ and a narrower range of levels. Repeating the cut must end at two adjacent levels, since constant vectors have $\Phi=0$.

For a prefix of $k$ copies of $a_j$ followed by $D-k$ copies of $a_{j-1}$,
\[
  \Phi(c)/d_j^2=X_k^2-Dk+2Dw_j(X_k-k).
\]
Since $X_k\ge k$, the largest $w_j$ gives the strongest test. At $w_j=w$, the quadratic in $X_k$ is negative at $k$ and has upper root $G_w(k)$. This proves the criterion.
\end{proof}

\subsection{Isolating \texorpdfstring{$D!$}{D!} Permutations and the ACT Bound}
\label{sec:act}

On the plane $\sum_i x_i=D$, the prefix inequalities define a permutohedron. Its vertices are the permutations of $v$. They all have the same norm, so the sphere of that radius meets the polytope only at its vertices (\cref{fig:const-permutohedron}b). We can test for these vertices without sorting.

\begin{lemma}[Permutation witnesses]\label{lem:witness}
Fix $\M$ with at least two magnitudes and $D\ge2$.
Let $v_i=G_w(i)-G_w(i-1)$, $\eta=\norm v_2$ and $W$ be the set of all coordinate permutations of $v$.
Then $W$ has $D!$ distinct positive vectors.
Given a solver exact on the positive unit sphere, one can decide membership in $W$ on all of $\R^D$ using at most one solver call, $O_{\M}(D)$ extra scalar operations and no additional floor calls.
The solver may return a rounding scale, an optimal gain, an optimal codeword or the exact minimum squared error.
\end{lemma}
\begin{proof}
Since $G_w$ is strictly increasing and strictly concave with endpoints $0,D$, its differences satisfy $v_1>\cdots>v_D>0$ and sum to $D$. All $D!$ permutations attain every prefix bound with equality and have score $F_*=\sqrt D$.

Conversely, suppose $x>0$, $\sum_i x_i=D$, $\norm x_2=\eta$, and $F_*(x)=\sqrt D$. Write $x^\downarrow=(x_{(1)},\dots,x_{(D)})$ in nonincreasing order. By \cref{thm:const-crit}, $G_w(k)-X_k\ge0$, with equality at $k=D$. Since $\norm{x^\downarrow}_2=\norm v_2$, summation by parts gives
\[
  -\tfrac12\norm{v-x^\downarrow}_2^2
  =\langle v-x^\downarrow,x^\downarrow\rangle
  =\sum_{k=1}^{D-1}(G_w(k)-X_k)(x_{(k)}-x_{(k+1)})\ge0,
\]
so $x$ is a permutation of $v$.

To test membership, compute $\eta$ and reject unless $x$ passes the positivity, sum and squared-norm checks. Query the solver on $x/\eta$. By symmetry we may take the absolute value of a signed gain or scale.

A scale $\tilde t$ or gain $\tilde\alpha$ gives $t=\abs{\tilde t}/\eta$ or $t=1/(\eta\abs{\tilde\alpha})$ on $x$, since the optimal score is positive. Accept if both extreme roundings of $tx$ satisfy $A^2\le DB$. By \cref{lem:collinear}, one attains the optimum even with ties. For a codeword, test its magnitudes directly. If the solver returns the minimum squared error on $x/\eta$, accept if it is at least $1-D/\eta^2$. The extra work is $O_{\M}(D)$.
\end{proof}

All normalized witnesses admit the same optimal gain $1/(\eta L)$ via $(L,\ldots,L)$. The test decides whether the original input $x$ belongs to $W$ without identifying a particular permutation.

The cost of an algebraic computation tree (ACT)~\cite{BenOr1983} is its height.

\begin{theorem}[Tight ACT complexity]\label{thm:act-lb}
For fixed $\M$ with at least two magnitudes and $D\ge 2$, returning an optimal gain, a rounding scale that selects an optimal codeword, an optimal codeword, or the exact minimum squared error has deterministic ACT complexity $\Theta_{\M}(D\log D)$, even on the positive unit sphere.
\end{theorem}
\begin{proof}
Sorting the $O_{\M}(D)$ crossings by comparisons and scoring the prefixes gives the upper bound. For the converse, a solver of height $h$ gives a membership test for $W$ of height $h'=h+O_{\M}(D)$ by \cref{lem:witness}. Since $W$ consists of $D!$ isolated points, Ben-Or's component bound for ACTs~\cite[Theorem~3]{BenOr1983} (see also the no-floor case of \cref{lem:path-mass}) gives $D!\le 2^{O(D+h')}$, hence $h=\Omega_{\M}(D\log D)$.
\end{proof}

\subsection{Time and Floor-Call Lower Bounds}
\label{sec:pathcount}

Unroll a bounded-floor RAM computation (\cref{sec:machine}) into a tree. Each history of test and floor outcomes fixes all addresses, and $\ceil{\log R}$ binary comparisons suffice to simulate a floor call. A solver taking at most $T$ steps thus gives an ACT of height $O(T\log R)$, so \cref{thm:act-lb} implies $T=\Omega_{\M}(D\ceil{\log_R D})$. Counting the actual outcomes at each floor node also lets us bound the expected time and the number of floor calls.

\begin{theorem}[Time and floor-call tradeoff]\label{thm:floor-tradeoff}
Fix $\mathcal C=\pm\M$ with $\abs{\M}\ge2$ and an integer $2\le R\le D$. Let $Y$ be uniform on the normalized witness set $\widehat W=\{x/\eta:x\in W\}$ of \cref{lem:witness}. Let $T(Y)$ and $Q(Y)$ count the steps and floor calls of a deterministic bounded-floor solver. Every such solver exact on the positive unit sphere satisfies the following bound with base-$2$ logarithms and a constant $\kappa_{\M}$ depending only on $\M$.
\begin{equation}\label{eq:floor-tradeoff}
  \log(D!)-\kappa_{\M}D\le 2\,\mathbb E T(Y)+(\log R-1)\,\mathbb E Q(Y)
   \le(1+\log R)\,\mathbb E T(Y).
\end{equation}
Consequently, $\mathbb E T(Y)=\Omega_{\M}(D\ceil{\log_R D})$, completing \cref{thm:bounded}. Moreover, at $R=D$:
(1)~if $\mathbb E Q(Y)\le(1-\varepsilon)D$ for fixed $0<\varepsilon<1$, then $\mathbb E T(Y)\ge(\varepsilon/2)D\log D-O_{\M}(D)$; and
(2)~if $\mathbb E T(Y)\le C_0D$ for fixed $C_0>0$, then $\mathbb E Q(Y)\ge D-O_{\M,C_0}(D/\log D)$, matching the leading constant~$1$ of \cref{thm:reuse-ub}.
\end{theorem}

\begin{proof}
Apply the weighted Kraft inequality of \cref{lem:path-mass} to the membership test of \cref{lem:witness}. Ben-Or's component bound~\cite[Theorem~2]{BenOr1983} accounts for how many isolated inputs can reach a leaf. Measuring costs in bits, we obtain a mean cost of at least $\log(D!)$ by Jensen's inequality (\cref{thm:charge}), as in Hu et al.~\cite[Proposition~6.3]{HuEtAl2024}.

An ordinary step has weight at most $4$ and thus costs at most two bits. A floor node $u$ with $b_u$ distinct integer outcomes has weight $2b_u$, costing $1+\log b_u\le1+\log R$ bits. The extra checks and the factor $3^D$ in~\eqref{eq:path-mass} contribute at most $\kappa_{\M}D$ bits, so
\[
  \log(D!)-\kappa_{\M}D
  \le 2\,\mathbb E[T(Y)-Q(Y)]+(1+\log R)\,\mathbb E Q(Y).
\]
Expanding and using $Q(Y)\le T(Y)$ gives~\eqref{eq:floor-tradeoff}. Since $\log(D!)=D\log D-O(D)$ and $1+\log R\le2\log R$, the expected time bound follows. Setting $R=D$ gives (1) and (2). For the exponential tail and cumulative log-branching bounds, see \cref{thm:charge,cor:floor} in \cref{app:path-mass}.
\end{proof}

\subsection{General Scaled Codebooks}
\label{sec:asym-dichotomy}

For symmetric codebooks, the single-magnitude case is the only exception to the algebraic lower bound. The two-level codebooks $\{0,1\}$ and $\{-a,+a\}$ show what matters more generally. A positive coordinate crosses the midpoint of $\{0,1\}$ as the scale grows. The midpoint of $\{-a,+a\}$ is zero, so the sign alone fixes the choice.

\begin{theorem}[Complete dichotomy]\label{cor:asym-dichotomy}
Fix a finite $\mathcal C\subset\R$ with at least two levels and allow either nonnegative or signed gains. For $\mathcal C=\{-a,+a\}$, $a>0$, sign alignment takes $O(D)$ algebraic steps without floor. For every other $\mathcal C$, the optimal deterministic worst-case times are
\[
  \Theta_{\mathcal C}(D\log D)\quad\text{on ACTs},\qquad
  \Theta_{\mathcal C}(D\ceil{\log_R D})\quad\text{on the bounded-floor RAM}.
\]
Assume $D\ge2$ throughout and $2\le R\le D$ on the RAM. The RAM upper bound uses $O_{\mathcal C}(D)$ extra space and at most $D\ceil{\log_R D}$ floor calls across both orientations. The upper and lower bounds apply to all four outputs in \cref{sec:models}, with the lower bounds valid even on the unit sphere. At $R=D$, any solver exact on the sphere with expected running time at most $C_0D$ on the corresponding uniform witness distribution makes at least $D-O_{\mathcal C,C_0}(D/\log D)$ floor calls in expectation, for any fixed $C_0>0$.
\end{theorem}

For the upper bound, we score the initial and final states of each orientation before pruning. We scale $1/\abs{y_i}$ once and reuse its digits for both $y$ and $-y$, so signed gains require no extra floor calls.

The cut identity used in the lower bound also holds for negative levels. For nonnegative gains we reflect the codebook if needed to obtain a positive midpoint. Signed gains allow both orientations. Let $w$ be the largest ratio $a/d$ over adjacent pairs $(a,a+d)$ with $d>0$ in the allowed codebooks. A positive midpoint $a+d/2$ ensures $w>-1/2$. Extending~\eqref{eq:G-def} to $-1/2<w<0$ gives $G_w(0)=-2Dw$. Replacing this value by the empty prefix sum $0$ increases only the first difference, so the differences remain positive and strictly decreasing (\cref{app:lb-proofs}).

\section{Related Work and Discussion}
\label{sec:related}

\paragraph{Exact scale sweeps and lattice bucketing.}
Exact single-factor updates in ternary matrix decomposition~\cite{OLearyPeleg1983,KoldaOLeary1998} sort by magnitude. Angular binary coding~\cite{GongKVL2012} sorts input values, and GLRT noncoherent PAM detection~\cite{RyanCollingsClarkson2007} sorts critical scales. Each sweep takes $O(D\log D)$ time on unsorted inputs.

In the crossing matrix, rows correspond to coordinates and columns to midpoints. Idelbayev et al.~\cite{Idelbayev2021} presort the coordinates and merge the columns in $O(DK\log K)$ time. Multi-bit RaBitQ~\cite{GaoEtAl2025} merges the nonempty rows with a min-heap in $O(2^b D\log D)$ time.

For post-training weight quantization, PiSO~\cite[Section~3.1]{AmboageEtAl2026} sorts the crossings, then scans them in $O(DK)$ time per output channel when the Hessian is diagonal. Without calibration data, its objective reduces to that of Idelbayev et al.

Linear-time nearest-point algorithms for Coxeter and $A_n^*$ lattices~\cite{McKilliamCSQ2008,McKilliamSC2010,Reznik2026} also bucket crossings. Along $y+\lambda\mathbf{1}_D$, each coordinate crosses once at unit speed. Along $ty$, coordinate $i$ moves at speed $\abs{y_i}$ and may cross several unequally spaced midpoints. We use $\Delta B=2\tau\Delta A$ to bound the width of an optimal interval (\cref{lem:separation}). \Cref{tab:related} in \cref{app:related-extra} compares the methods that do not require a Hessian estimated from calibration data.

\paragraph{Computational models.}
The maximum gap problem also separates ACTs from RAMs with floor~\cite[Section~6.4]{PreparataShamos1985}. For quantization with a fixed codebook, we obtain linear time even with $R=D$ fixed in advance and $\Theta(\log D)$-bit words.

Seiller et al.~\cite{SeillerEtAl2024} relate component counts to depth via topological entropy. Counting components of the interior, as in the RAM bound of Ben-Amram and Galil~\cite{BenAmramGalil2001}, would miss every point of our finite witness set $W$. We count isolated points along each path and track the number $b_u$ of possible integer outcomes at each floor call.

\paragraph{Choosing a scan.}
With unrestricted floor, direct bucketing visits $H/E$ slots per crossing for $E>0$, just two for ternary codes. Small jumps in $B$ can make this ratio large on learned grids such as KVQuant's~\cite{HooperEtAl2024} or on FP4~\cite{LinWan2026}. Two-pass grouping then replaces $H$ by $\ceil{H/E}$ in the time bound (\cref{sec:uniform-rabitq}).

On symmetric uniform grids, adaptive subdivision within blocks needs only $O(D)$ space. If probes prune most crossings, we can scan the rest at fixed width (\cref{app:bench}). With floor restricted to $[0,D)$, \cref{alg:reuse} uses one call per retained coordinate.

\paragraph{Encoding with a shared gain.}
Fitting a weight block's gain to a given codeword takes one pass. With fixed levels and unit-cost floor, jointly optimizing the codeword and a real gain takes linear time. Restricting the gain to powers of two can raise the minimum error.

RaBitQCache's one-bit KV code~\cite{LiEtAl2026} needs only sign alignment. TurboQuant's MSE quantizer~\cite{ZandiehEtAl2026} follows RaBitQ~\cite{GaoLong2024,GaoEtAl2025} in applying a random rotation before scalar quantization. Joint fitting applies after rotation when the gain is free.

For multi-bit RaBitQ, exact encoding after rotation took $0.85\text{--}7.98\,\mu\mathrm{s}$ per vector on one CPU thread. Our encoder attained the optimal score in all $80{,}000$ cases (\cref{app:bench}).

SAQ's code adjustment quantizer (CAQ) optimizes cosine similarity over the same directions as RaBitQ~\cite[Lemma~3.1]{LiEtAl2025SAQ}. At 4 bits, our encoder attained the minimum MSE at $1.61\text{--}3.89\times$ the throughput of the official CAQ implementation on all four datasets (\cref{tab:rabitq-bench}). At 8 bits, our encoder was slightly faster on three datasets and slower on SIFT.

\paragraph{Conclusion.}
Finding even one optimal gain can cost as much as sorting when only arithmetic and comparisons are available. The width bound tells us how coarsely we can group crossings without losing an optimum. With unit-cost floor, this gives linear time for any fixed codebook.

Rounding at a trial scale gives a candidate codeword and a residual that can rule out an entire interval. On GIST at 8 bits, pruning left just $4.31$ of $121{,}920$ crossings per vector on average. This exact encoder preserves RaBitQ's bit layout and query algorithm.

\filbreak
\paragraph{AI disclosure.}
Generative AI was used extensively in proof exploration and simplification, Lean~4 formalization, literature screening, and prose editing. \Cref{app:lean} details the scope and assumptions of the Lean~4 verification. The authors verified all proofs and citations and take full responsibility for the paper.

\begingroup
\small\raggedright\linespread{0.96}\selectfont
\let\oldthebibliography\thebibliography
\renewcommand{\thebibliography}[1]{\oldthebibliography{#1}\setlength{\itemsep}{0pt}\setlength{\parsep}{0pt}\setlength{\parskip}{0pt}}
\bibliographystyle{alpha}
\bibliography{refs}
\endgroup

\appendix
\counterwithin{table}{section}
\counterwithin{figure}{section}
\counterwithin{algorithm}{section}
\makeatletter
\renewcommand{\theHalgorithm}{\thesection.\arabic{algorithm}}
\makeatother

\section{Models, Notation, and Scale-Path Lemmas}

\subsection{Computational Models}
\label{sec:machine}

Algorithms are deterministic and halt on all valid inputs. Logarithms are base~$2$ unless noted. For fixed codebooks the bounds are asymptotic in $D$ and uniform over $2\le R\le D$ where applicable. Constants indexed by the codebook or its magnitudes may depend on the levels (\cref{tab:notation}).

\paragraph{Real RAM.}
We add real-to-word floor to the two-memory RAM of Erickson, van der Hoog, and Miltzow~\cite{EricksonEtAl2019}. In the \emph{bounded-floor} model we fix an integer $2\le R\le D$ before reading the input.
\[
  \flR(z)=\floor z\in\{0,\ldots,R-1\}\qquad\text{is legal only for }0\le z<R.
\]
Word registers initially hold $D,R$ and real memory holds $y\in\R^D$. Codebook levels are constants. All other initial data are independent of $y$. Only words can address memory. In the bounded model $\Theta(\log(D+1))+O_{\mathcal C}(1)$ bits suffice to index linear-size arrays.

Each step executes one scalar instruction from a fixed set. Real operations are exact $+,-,\times,/$, principal square roots, binary sign tests on reals or differences, and $\flR$. Zero divisors and negative radicands are illegal. Word operations (addition, subtraction, logic, comparison), word-to-real conversions, copies, loads, stores and output writes each take one step.

Only test answers and floor results pass information from reals to words or control flow. Memory access cannot round a real, read its bits or branch on exceptions.

With \emph{unrestricted floor}, flooring a nonnegative real and accessing an array each take one step. Words hold the keys and indices of \cref{sec:direct-sub,sec:uniform-rabitq} even for variable $K$ or $b$. With unrestricted floor and multiplication, a real RAM can solve every problem in $\mathrm{NP}$ in polynomial time~\cite[Appendix~E]{deBergEtAl2026}.

\paragraph{Algebraic computation trees.}
An ACT uses the same real arithmetic and binary tests with fixed real constants, no floor and no indirect addressing. Its height counts operations on a longest path. Outputs are inputs, constants or previously computed values.

\subsection{Notation and Proofs of the Scale-Path Lemmas}
\label{app:geometry}
For any codebook, $L=\max_{\beta\in\mathcal C}\abs\beta$, $A=y^\top\hat c$, $B=\norm{\hat c}_2^2$ and $E$ counts positive-scale crossings. \Cref{tab:notation} specializes~\eqref{eq:transition} to symmetric codebooks (\cref{sec:uniform-rabitq}).

\begin{table}[H]
\centering
\caption{Main notation. For $B>0$ the score is $\max(A,0)/\sqrt B$ for nonnegative gains and $\abs A/\sqrt B$ for signed gains. For $B=0$ it is zero.}
\label{tab:notation}
\footnotesize
\setlength{\tabcolsep}{3pt}
\begin{tabular}{@{}l>{\raggedright\arraybackslash}p{5.1cm}@{\quad}l>{\raggedright\arraybackslash}p{5.2cm}@{}}
\toprule
Symbol & Meaning & Symbol & Meaning \\
\midrule
$D,\, y\in\R^D$ & Dimension and unsorted input & $\tau_{ij}=h_j/x_i$ & Critical scale for $x_i>0$ \\
$x_i,\, S,\, N$ & $\abs{y_i}$, $\sum_i x_i$, nonzero count & $E=Nm$ & Number of crossings \\
$\mathcal C,\, K$ & Codebook and its size & $\Delta A_{ij},\,\Delta B_{ij}$ & $d_jx_i$ and $p_j=2\tau_{ij}\Delta A_{ij}$ \\
$\M,\, L$ & Magnitudes $a_0<\dots<a_m=L$ & $(A_0,B_0),\,(A_f,B_f)$ & States at $t=0^+$ and $t\to\infty$ \\
$d_j,\, h_j,\, p_j$ & Gap, midpoint, jump in $B$ & $P,\,\gamma$ & $B_f-B_0$ and smallest jump in $B$ \\
$c,\,\hat c$ & Magnitudes and signed codeword & $\rho,\,H$ & $(L^2-a_0^2)/(m\gamma)$ and $\ceil{2P/\gamma}$ \\
$A,\,B,\,F$ & $x^\top c$, $\norm c_2^2$, score $A/\sqrt B$ & $z(t),\,s$ & $A_f t-B_0$ and $\ceil{H/E}$ \\
$A^*,\, B^*,\, F_*$ & Optimal aggregates and score & $\Lout,\,\Rout,\,\bin_{ij}$ & Outer buckets and inner index \\
$\alpha,\, t$ & Gain and rounding scale & $U,\, r_i,\,\widehat r_i$ & $DL/S$, $h_1/(Ux_i)$, truncated key \\
$b$ & Grid bit width ($m=2^{b-1}-1$) & $D',\, q_0$ & Radix product, extra binary digits \\
$R,\,\flR,\,p$ & Floor range, instruction, $\ceil{\log_R D}$ & $X_k,\, w_j,\, w$ & Top-$k$ sum, ratios, largest ratio \\
$T_{\mathcal C},\,T_{\M}$ & Optimal worst-case times & $G_w,\,v_i,\,\eta$ & Envelope, differences, $\norm v_2$ \\
$T(y),\,Q(y)$ & Steps and floor calls on $y$ & $W,\,\widehat W$ & Permutations of $v$ and of $v/\eta$ \\
$\mathcal P(x),\,\omega_u$ & Execution path and node weight & $b_u,\,\mathcal I$ & Floor result count, $\sum_{u\text{ floor}}\log b_u$ \\
$\Phi(c)$ & $(x^\top c)^2-D\norm c_2^2$ & $J,\,\kappa_{\M}$ & Path cost and constant in~\eqref{eq:charge} \\
$\sigma\in\Sigma$ & $\{+1\}$ (nonnegative), $\{\pm1\}$ (signed) & $M$ & $\max_{\sigma\in\Sigma,\,\hat c\in\mathcal C^D}(\sigma y)^\top\hat c$ \\
$q,\,r$ & $\bin_{ij}=sq+r$, $0\le r<s$ & $h_{\min}$ & $\min_{h_j\ne0}\abs{h_j}$ for general levels \\
\bottomrule
\end{tabular}
\end{table}

For $M>0$, \cref{app:lb-proofs} uses $U=DL^2/M$ and $r_i=h_{\min}/(U\abs{y_i})$ for retained coordinates.

\begin{proof}[Proof of \cref{lem:notie}]
Write $\nu_*=\norm{\hat c^*}_2$. Since $A_f\ge A^*>0$, the final codeword gives $F_*\ge A_f/\sqrt{B_f}\ge A_f/(L\sqrt D)$, so $t_*=\nu_*/F_*\le DL^2/A_f$.
For $\nu=\norm{\hat c}_2$, adapting the identity of~\cite[Appendix~A]{GaoEtAl2025} with $A^*=F_*\nu_*$ and $A\le F_*\nu$ gives
\[
  \norm{t_*y-\hat c}_2^2-\norm{t_*y-\hat c^*}_2^2
  =(\nu-\nu_*)^2+2t_*(F_*\nu-A)\ge0.
\]
Thus $\hat c^*$ is a nearest rounding, and equality forces $\nu=\nu_*$ and $A=A^*$. A tie at $y_i\ne0$ would let us change $A$ by switching that coordinate alone. At $y_i=0$ only the sign of a least-magnitude level can vary.
\end{proof}

\begin{proof}[Proof of \cref{lem:collinear}]
All nearest roundings have the same $\norm{ty-\hat c}_2^2$, so $2tA-B$ is constant. Breaking ties by magnitude minimizes or maximizes $B$ coordinatewise. Hence all pairs lie on the segment joining the two extreme pairs, even if it is a single point. Let $C$ be the larger endpoint score. Both endpoints satisfy $A\le C\sqrt B$, including $A=B=0$. Concavity of the square root gives the same inequality throughout the segment. Since $C\ge0$, this bounds $\max(A,0)$ by $C\sqrt B$ as well.
\end{proof}

\section{Algorithmic Proofs and Unrestricted-Floor Supplements}
\label{app:alg-proofs}

\subsection{Coordinate-Read Lower Bound}

\begin{proposition}[Coordinate-read lower bound]
\label{prop:reads}
Fix a codebook $\mathcal C=\{\beta_0<\dots<\beta_{K-1}\}$ with $K\ge2$ and $\mathcal C\ne\{-a,+a\}$. For nonnegative gains orient $\mathcal C$ to have a positive midpoint, reflecting both codebook and input if needed. All positive inputs below refer to this orientation.
For $D\ge2$ and either gain convention, any deterministic solver that returns a rounding scale selecting an optimal codeword on every $x\in\R_{>0}^D$ must read at least $D-1$ coordinates in the worst case. At ties, one optimal rounding after refitting suffices.

For $D=1$ and nonnegative gains, let $\beta_{k_0}$ have least absolute value, breaking ties upward. The solver must read $x_1$ if $\beta_{k_0}\le0$, whereas zero reads suffice if $\beta_{k_0}>0$.
\end{proposition}

\begin{proof}[Proof of \cref{prop:reads}]
Suppose the solver skips $i,j$ on $(1,\ldots,1)$. Under either gain convention some constant codeword fits exactly, so the returned $t$ is nonzero. Setting $x'_i=\Lambda^2$ and $x'_j=\Lambda$ leaves the execution unchanged. For large $\Lambda$ both entries round to the same extreme level for either sign of $t$.

Yet $x'/\Lambda^2\to e_i$, where every optimal codeword has $\abs{\hat c_i}>\abs{\hat c_j}$. Indeed, the score numerator at $e_i$ is $\max(\hat c_i,0)$ for nonnegative gains and $\abs{\hat c_i}$ for signed gains. To maximize a positive score, all other entries must have minimum magnitude. If that minimum is zero, $\abs{\hat c_i}>0$ suffices. Otherwise the score increases strictly with the numerator. For nonnegative gains the best choice $\beta_{K-1}$ exceeds the minimum magnitude by the positive midpoint assumption. For signed gains the maximum magnitude is optimal and strictly exceeds the minimum.

By continuity and finiteness of the codebook, equal entries at $i,j$ remain suboptimal near $e_i$. Positive rescaling preserves optimality, contradicting the choice of $t$ on $x'$.

For $D=1$ and nonnegative gains, small positive arguments round uniquely to $\beta_{k_0}$. If $\beta_{k_0}\le0$, any fixed $t>0$ fails for small $x_1>0$ since a positive level fits exactly. Otherwise every positive argument rounds to a positive level, so any $t>0$ works.
\end{proof}

\subsection{Uniform Grids, Scale Windows and Linear Workspace}

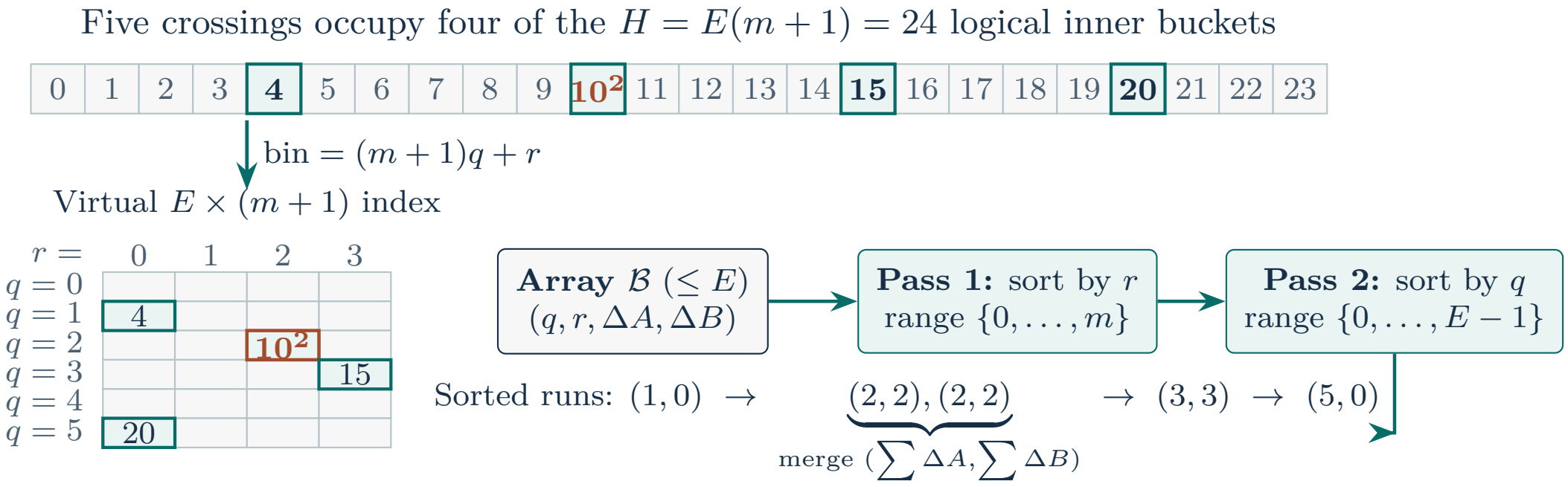
\begin{figure}[!htbp]
\centering
\begin{tikzpicture}[font=\scriptsize]
  \node[ink,anchor=south] at (5.76,3.42) {\footnotesize Five crossings occupy four of the $H=E(m+1)=24$ logical inner buckets};
  \foreach \k in {0,...,23}{
    \fill[black!3] (\k*0.48,2.92) rectangle ({(\k+1)*0.48},3.36);
    \draw[rulegray] (\k*0.48,2.92) rectangle ({(\k+1)*0.48},3.36);
    \node[muted] at ({\k*0.48+0.24},3.14) {\k};
  }
  \foreach \k in {4,10,15,20}{
    \fill[tint] (\k*0.48,2.92) rectangle ({(\k+1)*0.48},3.36);
    \draw[accent,line width=0.8pt] (\k*0.48,2.92) rectangle ({(\k+1)*0.48},3.36);
  }
  \node[ink,font=\scriptsize\bfseries] at ({4*0.48+0.24},3.14) {4};
  \node[highlight,font=\scriptsize\bfseries] at ({10*0.48+0.24},3.14) {10\textsuperscript{2}};
  \node[ink,font=\scriptsize\bfseries] at ({15*0.48+0.24},3.14) {15};
  \node[ink,font=\scriptsize\bfseries] at ({20*0.48+0.24},3.14) {20};

  \draw[accent,->,>=Stealth,line width=0.9pt] (1.92,2.86)--(1.92,2.24)
    node[midway,right,ink] {$\bin = (m+1)q + r$};

  \node[ink,anchor=south] at (1.92,1.84) {Virtual $E \times (m+1)$ index};
  \node[muted,anchor=east] at (0.60,1.66) {$r=$};
  \foreach \r in {0,...,3}{
    \node[muted] at ({0.96+\r*0.64},1.66) {$\r$};
  }
  \foreach \q in {0,...,5}{
    \node[muted,anchor=east] at (0.60,{1.38-\q*0.26}) {$q=\q$};
    \foreach \r in {0,...,3}{
      \fill[black!3] ({0.64+\r*0.64},{1.25-\q*0.26}) rectangle ({1.28+\r*0.64},{1.51-\q*0.26});
      \draw[rulegray] ({0.64+\r*0.64},{1.25-\q*0.26}) rectangle ({1.28+\r*0.64},{1.51-\q*0.26});
    }
  }
  \fill[tint] ({0.64+0*0.64},{1.25-1*0.26}) rectangle ({1.28+0*0.64},{1.51-1*0.26});
  \draw[accent,line width=0.8pt] ({0.64+0*0.64},{1.25-1*0.26}) rectangle ({1.28+0*0.64},{1.51-1*0.26});
  \node[ink] at ({0.96+0*0.64},{1.38-1*0.26}) {4};

  \fill[tint] ({0.64+2*0.64},{1.25-2*0.26}) rectangle ({1.28+2*0.64},{1.51-2*0.26});
  \draw[highlight,line width=0.85pt] ({0.64+2*0.64},{1.25-2*0.26}) rectangle ({1.28+2*0.64},{1.51-2*0.26});
  \node[highlight,font=\scriptsize\bfseries] at ({0.96+2*0.64},{1.38-2*0.26}) {10\textsuperscript{2}};

  \fill[tint] ({0.64+3*0.64},{1.25-3*0.26}) rectangle ({1.28+3*0.64},{1.51-3*0.26});
  \draw[accent,line width=0.8pt] ({0.64+3*0.64},{1.25-3*0.26}) rectangle ({1.28+3*0.64},{1.51-3*0.26});
  \node[ink] at ({0.96+3*0.64},{1.38-3*0.26}) {15};

  \fill[tint] ({0.64+0*0.64},{1.25-5*0.26}) rectangle ({1.28+0*0.64},{1.51-5*0.26});
  \draw[accent,line width=0.8pt] ({0.64+0*0.64},{1.25-5*0.26}) rectangle ({1.28+0*0.64},{1.51-5*0.26});
  \node[ink] at ({0.96+0*0.64},{1.38-5*0.26}) {20};

  \node[draw=ink,rounded corners=2pt,fill=black!3,inner sep=4.5pt,align=center,text=ink] (arrB) at (5.35,1.25)
    {\textbf{Array $\mathcal{B}$} ($\le E$)\\$(q,r,\Delta A,\Delta B)$};
  \node[draw=accent,rounded corners=2pt,fill=tint,inner sep=4.5pt,align=center,text=ink] (pass1) at (8.68,1.25)
    {\textbf{Pass 1:} sort by $r$\\range $\{0,\dots,m\}$};
  \node[draw=accent,rounded corners=2pt,fill=tint,inner sep=4.5pt,align=center,text=ink] (pass2) at (12.12,1.25)
    {\textbf{Pass 2:} sort by $q$\\range $\{0,\dots,E-1\}$};

  \draw[accent,->,>=Stealth,line width=0.85pt] (arrB.east)--(pass1.west);
  \draw[accent,->,>=Stealth,line width=0.85pt] (pass1.east)--(pass2.west);

  \node[ink,anchor=west] (runs) at (3.45,0.08)
    {Sorted runs: $(1,0)\ \to\ \underbrace{(2,2),(2,2)}_{\text{merge }(\sum\Delta A,\sum\Delta B)}\ \to\ (3,3)\ \to\ (5,0)$};
  \draw[accent,->,>=Stealth,line width=0.85pt] (pass2.south)|-(runs.east);
\end{tikzpicture}
\caption{Two-pass grouping on a symmetric uniform grid (\cref{alg:rabitq}) for $x=(14,7)$ and $b=3$. The superscript~$2$ marks two crossings in bucket~$10$ that form one run with key $(2,2)$. Here $D=N=2$, $S=21$, $m=3$, $E=6$, $m+1=4$, and $H=24$ ($z=73.5j/x_i-0.5$): five crossings lie in $[0,24)$ (buckets $4,10,10,15,20$) and one ($z=31$) lies in $\Rout$. Writing $\bin=(m+1)q+r$ gives two counting-sort passes with key ranges of sizes $m+1$ and $E$.}
\label{fig:rabitq-grid}
\end{figure}

In \cref{fig:rabitq-grid}, the $H=E(m+1)$ buckets form a virtual grid. Two counting sorts group at most $E$ records by $(q,r)$ without allocating empty cells. A scan combines each run, including the two crossings in bucket~$10$.

\begin{remark}[Fixed positive scale windows]\label{rem:window}
For any finite codebook, restrict rounding to scales $t\in[t_{\min},t_{\max}]$ with $t_{\min}>0$~\cite{GaoEtAl2025} and refit the gain over $\alpha\ge0$.
At each endpoint $t$, the two roundings $\hat c^\pm(t)$ suffice (\cref{lem:collinear}).
Along the path from $\hat c^+(t_{\min})$ to $\hat c^+(t_{\max})$, $A$ is nondecreasing, so zero gain is optimal if the final $A$ is nonpositive.
For any interior optimum of positive score, \cref{lem:separation} places $B/A$ strictly between the adjacent crossings. These fall in distinct buckets of \cref{alg:direct} applied to $(t_{\min},t_{\max}]$ with this path's endpoints and minimum jump in $B$.
The window attains the global optimum exactly when it contains a scale yielding an optimal codeword.
\end{remark}

\filbreak
\begin{corollary}[Linear workspace for the uniform grid]\label{cor:linear-space}
Under the assumptions of \cref{thm:rabitq}, exact quantization takes $O(D+E)$ worst-case time and $O(D)$ extra space, with constants independent of $b$.
\end{corollary}
\begin{proof}
\emph{Distance to a crossing.}
Fix a global optimum $c^*$ and write $A=A(c^*)$, $B=B(c^*)$, $C=F_*$ and $t_*=B/A=A/C^2$.
For $x_i>0$ and $1\le j\le m$ we claim that
\[
  \abs{t_*-\tau_{ij}}\ \ge\ \frac{j}{2LS}, \qquad \tau_{ij}=\frac{j}{x_i}.
\]
As in \cref{lem:separation}, compare scores after refitting the gain. Here we change only coordinate $i$, so the comparison applies even to crossings far from $t_*$. Write $c_i^*=k+\tfrac12$.
If $j\le k$, lowering this magnitude by one gives $(A-x_i)^2\le C^2(B-2k)$.
Thus $t_*-\tau_{ij}\ge x_i/(2C^2)=t_*x_i/(2A)\ge j/(2A)$.
If $j>k$, raising it by one gives $(A+x_i)^2\le C^2(B+2k+2)$.
Then $\Delta=\tau_{ij}-t_*\ge t_*x_i/(2A)$, so $(2A+x_i)\Delta\ge j$.
Since $A\le LS$ in the first case and $A+x_i\le LS$ in the second, the claim follows.

\emph{One block at a time.}
List the $N$ nonzero magnitudes once, accounting for the others by adding $(D-N)/4$ to $B$.
Score the initial and final states. By \cref{lem:separation}(3) it remains to search $[B_0/A_f,B_f/A_f]$, of length $Nm(m+1)/(LS)$.
Set $\delta_0=1/(4S)$ and divide this interval into blocks of length $N\delta_0$, shortening the last as needed. There are $O(m)$ blocks.
For each block $(u,v]$, score $c^+(u)$ and enumerate the crossings
\[
  \min\{m,\floor{ux_i}\}<j\le\min\{m,\floor{vx_i}\}
\]
for each listed coordinate. There are at most $N+(v-u)S\le 5N/4$ in the block.
In $O(N)$ time distribute them among at most $N$ buckets of width $\delta_0$ by the index $\ceil{(\tau_{ij}-u)/\delta_0}-1$.

\emph{Refinement.}
Visit nonempty buckets in order. For a bucket $I$ of length $\abs I$, apply all its updates together and score the resulting state if
\[
    2LS\abs I\ \le\ \max_{\tau_{ij}\in I} j .
\]
Indeed, the crossing attaining the maximum rules out every point in the interior of $I$ as $t_*$.
Otherwise bisect $I$, partition its records in place and visit the nonempty halves from left to right.
All intervals are open on the left and closed on the right, so tied crossings stay together. An optimal scale on a boundary is tie-free by \cref{lem:notie}, and its state is scored on reaching that boundary.

At depth $\ell\ge0$ the width is at most $\delta_0/2^\ell$. Every crossing passed to the next depth therefore has $j<L/2^{\ell+1}$.
Each pair $(i,j)$ occurs in at most one block, so the sum of the bucket sizes in records is at most
\[
    E+\sum_{\ell\ge0} NL/2^{\ell+1}=E+NL=O(E).
\]
Each subdivision takes linear time in the number of records in its bucket. Pending nonempty ranges are disjoint and each contains a record. Keeping only these ranges on the stack takes $O(N)$ space even when $m>N$. Block setup costs $O(Nm)$ in total. Reading the input and recovering the codeword at the best scale take $O(D)$ time.
\end{proof}

A midpoint trial can skip an entire block. For $t=(u+v)/2$ and a feasible squared error $\bar e$, the residual bound in \cref{app:bench} rules out $(u,v]$ if
$\norm{tx-c^+(t)}_2^2-t^2\bar e>\norm x_2^2(v-u)^2/4$.
Zero coordinates contribute $(D-N)/4$ to the residual, so the $O(m)$ trials add only $O(Nm)=O(E)$ time even if no block is skipped.

\subsection{Bounded-Floor Mixed-Radix Implementation}
\label{app:reuse-details}

This subsection gives the register-level details omitted from \cref{sec:reuse}. To compute $R^{p-1}$ and $R_p=\ceil{D/R^{p-1}}$ without division or unrestricted floor, start at one in a real register and multiply by $R$ while the next product is below $D$. Add the resulting $R^{p-1}$ repeatedly from zero until the sum reaches $D$ or more. Counting these additions in a word gives $R_p\in\{2,\dots,R\}$ in $O(p+R)$ steps. Since $R^{p-1}<D$, we have $D\le D'=R^{p-1}R_p<D+R^{p-1}<2D$.

With $u_i$ initially $r_i=h_1/(Ux_i)\in(0,1)$, each digit $\flR(\lambda_\ell u_i)$ in \cref{alg:reuse} is legal because $0\le u_i<1$ and $\lambda_\ell\le R$. After round $\ell$, the remainder $u_i$ is the fractional part of $(\lambda_1\cdots\lambda_\ell)r_i$, since each radix is integral. The last $q_0$ bits use binary comparisons. Line~9 recovers $\widehat r_i=r_i-u_i/(D'2^{q_0})$ from the remainder without flooring $D'2^{q_0}r_i$.

In the ternary example $y=(10,27,1,11)$ with $R=D=4$, coordinate $y_4=11$ has $r_4=49/88$, and we can take $q_0=1$. One legal call $\operatorname{floor}_4(4r_4)=2$ leaves $u_4=5/22$. The comparison $2u_4<1$ gives the next bit, zero. Together the two digits give $\widehat r_4=(2\cdot2+0)/8=4/8$.

\begin{algorithm}[!htbp]
\caption{Shared first-crossing digit extraction and $m$-way merge under $\flR$ ($\mathcal C=\pm\M$, $m\ge1$)}
\label{alg:reuse}
\small
\begin{algorithmic}[1]
\Require Unsorted $y \in \R^D \setminus \{0\}$, floor range $2\le R\le D$; set $x_i=\abs{y_i}$, $S=\sum_i x_i$, $U=DL/S$, $p=\ceil{\log_R D}$, $\lambda_1=\dots=\lambda_{p-1}=R$, $\lambda_p=R_p=\ceil{D/R^{p-1}}$, $D'=R^{p-1}R_p$, and $q_0 = \max\bigl(0,\ceil{\log_2(2L^2 h_m/(\gamma h_1))}\bigr)$.
\State Let $\mathcal K = \{i : x_i > 0 \text{ and } h_1 < U x_i\}$. For each $i \in \mathcal K$, set $r_i \leftarrow h_1/(U x_i)$, $u_i \leftarrow r_i$, and $\mathrm{rank}_i \leftarrow 0$.
\For{$\ell = 1, \dots, p$}
  \State For each $i \in \mathcal K$, compute $k_i \leftarrow \flR(\lambda_\ell u_i)$ and update $u_i \leftarrow \lambda_\ell u_i - k_i$. \Comment{Legal: $0\le\lambda_\ell u_i<\lambda_\ell\le R$}
  \State Stable counting-sort $\mathcal K$ by $k_i \in \{0,\dots,\lambda_\ell-1\}$, then by $\mathrm{rank}_i \in \{0,\dots,D-1\}$; reassign consecutive ranks in $\{0,\dots,D-1\}$ to distinct $(\mathrm{rank}_i, k_i)$ pairs.
\EndFor
\For{$\ell = 1, \dots, q_0$}
  \State For each $i \in \mathcal K$, set $k_i \leftarrow 1$ if $2u_i \ge 1$ else $0$, and $u_i \leftarrow 2u_i - k_i$; refine $\mathrm{rank}_i$ as in line~4.
\EndFor
\State For each $i \in \mathcal K$, set $\widehat r_i \leftarrow r_i - u_i/(D'2^{q_0})$. Let $\pi$ list $\mathcal K$ in nondecreasing $\mathrm{rank}_i$ order (ties by index $i$).
\State Initialize $(A,B) \leftarrow (a_0 S, D a_0^2)$ and best pair $(A^*,B^*) \leftarrow (A,B)$.
\ForAll{$(i,j)$ from merging lists $\pi$ across $j=1,\dots,m$ by key $\widehat\tau_{ij} = U(h_j/h_1)\widehat r_i$ (ties: smaller $j$, then $i$)}
  \State $(A,B) \leftarrow (A + d_j x_i,\, B + p_j)$; update $(A^*,B^*)$ if $(A,B)$ improves $A^2/B$ ($0$ if $B=0$).
\EndFor
\State Output $t_* \leftarrow B^*/A^*$ and the nearest-magnitude rounding of $t_* x$ to $\M$ with signs of $y$ restored.
\end{algorithmic}
\end{algorithm}

\begin{example}[A prefix off the exact scale path]\label{ex:unreachable}
The midpoints of $\M=\{0,2,3\}$ are $1$ and $2.5$. For $D=R=3$ and $x=(48,19,14)$ we have $U=1/9$, $q_0=4$ and $48\widehat r=(9,22,30)$. In units of $U/48$, the keys $9,22,2.5\cdot9$ come first, from $(i,j)=(1,1),(2,1),(1,2)$ respectively. After the second crossing the prefix is $(2,2,0)$. Exact rounding would require $t\le2.5/48<1/19\le t$.
\end{example}

\section{Bounded-Floor Path-Weight and General-Codebook Proofs}
\label{app:lb-proofs}

\subsection{Path-Weight Bounds on the Bounded-Floor RAM}
\label{app:path-mass}

For a fixed solver on input $y$, let $T(y)$ count steps and $Q(y)$ count floor calls. Both ACTs and the bounded-floor RAM allow field operations, square roots and binary tests, and the bounded-floor RAM also allows $\flR$. Division by zero, negative radicands and out-of-range calls are illegal (\cref{sec:machine}). Only tests and floor calls pass information from reals to the discrete state, so fixing their outcomes fixes all addresses.

\begin{lemma}[Finite acceptance sets]\label{lem:path-mass}
For $D\ge1$, let a deterministic ACT or bounded-floor RAM program decide membership in a nonempty finite $V\subset\R^D$ on all of $\R^D$. Unroll its executions on $V$ into a tree. At a floor node $u$, let $b_u$ count the distinct integer results among inputs reaching $u$. Then
\begin{equation}\label{eq:path-mass}
  \sum_{x\in V}\frac{1}{3^D\prod_{u\in\mathcal P(x)}\omega_u}\le1.
\end{equation}
Here $\mathcal P(x)$ is the execution path. The weight $\omega_u$ is $3$ for a field operation or a real test, $4$ for a square root, $2b_u$ for a floor, and $1$ otherwise.
\end{lemma}

\begin{proof}
A fixed history determines every address and the symbolic operands of each instruction. Refine each test into three signs, each square root into zero or positive, and each call returning $k$ on argument $z$ into $z=k$ or $k<z<k+1$. Keep only branches reached by $V$.

At a leaf, introduce a fresh variable $z$ and a defining equation for each field operation. For division $z=a/b$ impose $zb=a$ and $b\ne0$. For a positive square root introduce $z$ with $z^2=a$ and $z>0$. For a zero root impose $a=0$ and substitute zero without adding a variable.

Each input reaching the leaf has a unique lift. Conversely, every solution of these quadratic equations and open conditions follows the same instructions and reaches this accepting leaf, so its input belongs to $V$. Thus there are only finitely many lifts. Each remains isolated after we drop the open conditions, since they hold in a neighborhood of that lift. With $n$ fresh variables, Ben-Or's component bound~\cite[Theorem~2]{BenOr1983} gives at most $3^{D+n}$ such points in the lifted space.

To sum these bounds over leaves, give the root mass one and pass $3^\delta/\omega_u$ of a node's mass to each child, where $\delta$ is the number of variables added on that edge. The children together receive at most the parent's mass. A test has at most three children and a floor at most $2b_u$, since refinement cannot add integer outcomes. A square root's zero and positive branches receive $1/4$ and $3/4$. All other instructions pass the full mass to one child. The leaf receives $3^n/\prod_u\omega_u$, enough to cover all its terms in~\eqref{eq:path-mass}. Summing over leaves proves the claim.
\end{proof}

Apply this count to the membership test of \cref{lem:witness}. On the solver's execution tree over $\widehat W=\{x/\eta:x\in W\}$, define the cumulative log-branching $\mathcal I(y)=\sum_{u\text{ floor on }\mathcal P(y)}\log b_u\le Q(y)\log R$.

\begin{proposition}[Pathwise Kraft, expectation, and tail bounds]\label{thm:charge}
Fix $\mathcal C=\pm\M$ with $\abs{\M}\ge2$ and an integer $2\le R\le D$. Let $Y$ be uniform on $\widehat W$. For every deterministic bounded-floor solver exact on the positive unit sphere, there is a constant $\kappa_{\M}$ depending only on $\M$ such that $J=2T-Q+\mathcal I+\kappa_{\M}D$ satisfies
\begin{equation}\label{eq:charge}
  \sum_{y\in\widehat W}2^{-J(y)}\le1,\qquad
  \mathbb E J\ge\log(D!),\qquad
  \Pr[J\le\log(D!)-\Delta]\le2^{-\Delta}\quad(\Delta\ge0).
\end{equation}
\end{proposition}
\begin{proof}
Apply \cref{lem:path-mass} to the membership test. All witnesses pass the same preliminary checks, preserving the solver's $b_u$. Taking logarithms, each non-floor step costs at most two bits. A floor costs $1+\log b_u$ bits, including one for the equality test even if $b_u=1$. The extra checks use no floors, so their cost and $D\log 3$ fit in $\kappa_{\M}D$. This gives a Kraft-type inequality for weighted paths. As in the comparison-tree argument of Hu et al.~\cite[Proposition~6.3]{HuEtAl2024}, Jensen's inequality yields the mean bound. Each input in the tail contributes at least $2^\Delta/D!$ to the sum.
\end{proof}

\begin{corollary}[Cumulative log-branching and high-probability floor-call bounds]\label{cor:floor}
Under the hypotheses of \cref{thm:charge}, if $\mathbb E T=o(D\log D)$, then $\mathbb E\mathcal I\ge(1-o(1))D\log D$ and $\mathbb E Q\ge(1-o(1))D\log_R D$. At $R=D$, if $\mathbb E T\le C_0D$, then $\mathbb E Q\ge D-O_{\M,C_0}(D/\log D)$; if $T\le C_0D$ on every witness, then $Q\ge D-O_{\M,C_0}(D/\log D)$ except on at most a $2^{-D}$ fraction of the witnesses.
\end{corollary}
\begin{proof}
By~\eqref{eq:charge}, $\mathbb E\mathcal I\ge\log(D!)-2\mathbb E T+\mathbb E Q-\kappa_{\M}D$. Use $\log(D!)=D\log D-O(D)$ and $\mathcal I\le Q\log R$. In particular, for $R=D$ and $\mathbb E T\le C_0D$ we have $(\log D)\mathbb E Q\ge D\log D-O_{\M,C_0}(D)$. If $R=D$ and $T\le C_0D$ on every witness, taking $\Delta=D$ gives $Q\ge D-O_{\M,C_0}(D/\log D)$ except on at most a $2^{-D}$ fraction of the witnesses.
\end{proof}

For general $R$, consider \cref{alg:reuse} on any nonempty family of valid inputs. Each floor node $u$ in round $\ell$ has $b_u\le\lambda_\ell\le R$, where $\lambda_\ell$ is the radix of that round, so $\mathcal I\le D\log D'<D\log(2D)$ on every input in the family, even when $\log_R D$ is not integral.

\subsection{General Codebooks}

\begin{proof}[Proof of \cref{cor:asym-dichotomy}]
Adjacent midpoints increase strictly, so all vanish only for $\{-a,+a\}$. In that case align signs and use gain $\norm y_1/(Da)$. Otherwise consider orientations $\sigma\in\Sigma$, with $\Sigma=\{+1\}$ for nonnegative gains and $\Sigma=\{+1,-1\}$ for signed gains.

\emph{One key for both orientations.}
For the ACT, sort and sweep the $O_{\mathcal C}(D)$ crossings of \cref{sec:direct-sub} on each $\sigma y$. For the RAM, set
\[
  L=\max_{\beta\in\mathcal C}\abs\beta,\qquad M=\max_{\sigma\in\Sigma}\sum_i\max_{\beta\in\mathcal C}\sigma y_i\beta.
\]
If $M\le0$, return zero gain. Otherwise $F_*\ge M/(L\sqrt D)$ by the codeword attaining $M$. On the winning orientation $0<A^*\le M$ and $B^*\le DL^2$, so $t_*=\sqrt{B^*}/F_*\le DL^2/M=:U$.

Let $h_{\min},h_{\max}$ be the extreme absolute nonzero midpoints and $\gamma$ the least absolute nonzero squared-norm jump. For $U\abs{y_i}>h_{\min}$ extract digits of $r_i=h_{\min}/(U\abs{y_i})$ once for both orientations. For a symmetric codebook, $M=LS$ and $h_{\min}=h_1$ recover the formulas of \cref{sec:reuse}. As in \cref{alg:reuse}, use $p=\ceil{\log_R D}$ calls to $\flR$ and a fixed $q_0\ge0$ with $2^{q_0}\ge 2L^2h_{\max}/(\gamma h_{\min})$.

Sort by $\widehat r_i$ once. For each $\sigma$, score both unpruned endpoints and merge the subsequences with $\sigma y_i h_j>0$ by $\widehat\tau_{ij}=U(\abs{h_j}/h_{\min})\widehat r_i$. Start at $t=0^+$ and use the original increments. Breaking ties by increasing $\abs{h_j}$ and then $i$ preserves level order even for zero keys.

At an interior optimum every crossing up to $\tau_-<t_*\le U$ survives. By \cref{lem:separation},
\[
  0\le\tau_{ij}-\widehat\tau_{ij}
  <\frac{Uh_{\max}}{h_{\min}D'2^{q_0}}
  \le\frac{\gamma}{2M}\le\frac{\gamma}{2A^*}<\tau_+-\tau_- .
\]
Thus the keys up to $\tau_-$ recover an optimal prefix, exactly as in \cref{thm:reuse-ub}. Round $\sigma y$ at $B^*/A^*$ and restore the sign $\sigma$ to the gain and scale. Each extra merge costs $O_{\mathcal C}(D)$ and uses no more floors.

\emph{The prefix criterion with negative levels.}
For nonnegative gains reflect both input and codebook if needed to obtain a positive midpoint. For signed gains maximize the nonnegative-gain score over $\mathcal C$ and $-\mathcal C$ on positive inputs. Thus any codeword beating $\sqrt D$ can be oriented to have positive dot product before sorting. Let $w$ be the largest $a/d$ over adjacent pairs $(a,a+d)$ in the allowed codebooks, where $d>0$. A positive midpoint gives $w>-1/2$ and a positive constant codeword scoring $\sqrt D$ when $\sum_i x_i=D$.

Let $x_1\ge\cdots\ge x_D>0$. If a codeword scores above $\sqrt D$, sorting it in this order cannot decrease its positive dot product. Repeated cuts (\cref{thm:const-crit}) preserve $\Phi>0$ on one piece at each step, though its dot product may change sign. We reach a codeword $c$ on adjacent levels, with $a+d$ on the first $k$ coordinates and $a$ elsewhere, $1\le k<D$. Since $X_k\ge k$ and $a/d\le w$, we have $0<\Phi(c)/d^2=X_k^2-Dk+2D(a/d)(X_k-k)\le X_k^2-Dk+2Dw(X_k-k)$.
The last quadratic is negative at $X_k=k$ and has upper root $G_w(k)$, extending~\eqref{eq:G-def} to $-1/2<w<0$. Conversely, if $X_k>G_w(k)$, using the pair attaining $w$ on this prefix gives $\Phi(c)>0$ and $x^\top c=d(Dw+X_k)>d(Dw+G_w(k))>0$. This proves the criterion.

Set $g_k=G_w(k)$ for $1\le k\le D$ and $g_0=0$. For $-1/2<w<0$, this lowers the formula's value at zero from $-2Dw$ to zero, increasing only the first difference. Strict increase and strict concavity still give $g_1-g_0>\cdots>g_D-g_{D-1}>0$ and $g_D=D$. Set $v_i=g_i-g_{i-1}$ and $\eta=\norm v_2$. Summation by parts as in \cref{lem:witness} isolates the $D!$ permutations of $v$.

\emph{One query.}
After the checks, query the solver once on $x/\eta$. The hard distribution is uniform on permutations of $v/\eta$. If the codebook was reflected, reflect both the query and the distribution. Undo any reflection on a returned codeword and test its score, or test the error as in \cref{lem:witness}. For a scale or gain use $t=\abs{\tilde t}/\eta$ or $1/(\eta\abs{\tilde\alpha})$ and test both extreme roundings of $tx$ in each allowed codebook. At least one admits an optimal rounding. Positive tied midpoints ensure that the extremes bound $B$ along $2tA-B=\mathrm{const}$. As in \cref{lem:collinear}, convexity of $\max(A,0)$ or $\abs A$ and concavity of $\sqrt B$ bound all tied scores by the better endpoint. Accept exactly when no tested score exceeds $\sqrt D$.

The reduction adds $O_{\mathcal C}(D)$ steps and no floors. Applying \cref{lem:path-mass} as in \cref{thm:act-lb,thm:charge} gives both time bounds. For the call bound argue as in \cref{cor:floor}.
\end{proof}

\paragraph{Geometry of the witnesses.}
For $w=0$, the witness $v_i=\sqrt D(\sqrt i-\sqrt{i-1})$ of \cref{lem:witness} gives the ternary facet normal of B\'ar\'any and Sim\'anyi~\cite{BaranySimanyi2005}. For $w\ge0$ the prefix bounds through $k=D$ describe the dual unit ball of the ordered weighted $\ell_1$ norm with weights $v$ on nonnegative inputs~\cite{ZengFigueiredo2014,JalaliJF2019}. Its face $\sum_i x_i=D$ is the permutohedron~\cite{Nathanson2021}.

\section{Comparison of Exact Quantization and Lattice Algorithms}
\label{app:related-extra}

\Cref{tab:related} compares the sweeps and lattice algorithms of \cref{sec:related}.

\begin{table}[H]
\centering
\caption{Exact sweeps and lattice algorithms. As in Idelbayev et al.~\cite{Idelbayev2021}, $K$ counts all levels.}
\label{tab:related}
\footnotesize
\begin{tabular}{@{}>{\raggedright\arraybackslash}p{2.70cm}>{\raggedright\arraybackslash}p{3.25cm}>{\raggedright\arraybackslash}p{1.60cm}>{\raggedright\arraybackslash}p{3.00cm}>{\raggedright\arraybackslash}p{3.75cm}@{}}
\toprule
Work & Problem / Objective & Input order & Worst-case time & Core mechanism \\
\midrule
Ryan et al.~\cite{RyanCollingsClarkson2007} & Real PAM noncoherent detection ($\max A^2/B$) & Unsorted & $O(D\log D)$ (fixed $K$) & Sort critical points, incremental $(A,B)$ \\
\addlinespace[3pt]
Idelbayev et al.~\cite{Idelbayev2021} & General scaled codebook MSE & \textbf{Sorted} (presorted) & $O(DK\log K)$ (excluding sort) & Merge crossings across levels \\
\addlinespace[3pt]
Gao et al.~\cite{GaoEtAl2025} & Multi-bit RaBitQ (Algorithm~1) & Unsorted & $O(2^b D\log D)$ & Min-heap of next crossings \\
\addlinespace[3pt]
McKilliam et al.~\cite{McKilliamSC2010} & Coxeter lattices (translation $y+\lambda\mathbf{1}_D$) & Unsorted & $O(D)$ (unrestricted floor); $O(D\log D)$ (sort) & Bucketing and selection \\
\addlinespace[3pt]
Reznik~\cite{Reznik2026} & Dual root lattice $A_n^*$ ($n=D-1$, $y+\lambda\mathbf{1}_D$) & Unsorted & $O(D)$ (unrestricted floor) & Two aggregates/bucket, $1$ crossing per coord. \\
\addlinespace[3pt]
\textbf{This paper} (\cref{thm:reuse-ub,thm:bounded,cor:asym-dichotomy}) & General scaled codebook, $\mathcal C\neq\{-a,+a\}$ (bounded $\flR$, $2\le R\le D$) & Unsorted & $\Theta_{\mathcal C}(D\ceil{\log_R D})$ ($=\Theta_{\mathcal C}(D)$ at $R=D$) & Shared digits per coordinate and multiway merging \\
\addlinespace[3pt]
\textbf{This paper} (\cref{thm:direct,thm:rabitq}) & Any fixed codebook or a $b$-bit symmetric uniform grid & Unsorted & $\Theta_{\mathcal C}(D)$ (fixed codebook);\; $O(D+E)$\textsuperscript{*} & Direct bucketing / two-pass $(q,r)$ grouping \\
\bottomrule
\end{tabular}
\par\smallskip
{\footnotesize\textsuperscript{*}Unrestricted floor, $E=N(2^{b-1}-1)$. On this grid, \cref{cor:linear-space} gives the same time bound in $O(D)$ space.}
\end{table}

\section{Companion Lean 4 Formalization}
\label{app:lean}

For symmetric codebooks and rounding-scale output, Lean~4 verifies the lower bounds end to end on the bounded-floor RAM (\cref{sec:machine}), assuming Ben-Or's component bound for quadratic systems without inequalities~\cite[Theorem~2]{BenOr1983}. Illegal divisions, square roots and floor calls fail explicitly.
Lean checks gain elimination~\eqref{eq:mse}, the symmetric cases of \cref{lem:notie,lem:collinear}, the gap bound in \cref{lem:separation}, the sorted prefix criterion of \cref{thm:const-crit}, the permutation witnesses of \cref{lem:witness},
the membership reduction, and the RAM case of \cref{lem:path-mass}. These yield the pathwise bound (\cref{thm:charge}) and the time and call lower bounds (\cref{thm:bounded,thm:floor-tradeoff,cor:floor}).

Lean checks the direct-bucketing invariant for symmetric codebooks and the invariants for two-pass grouping, digit extraction and prefix preservation (\cref{thm:direct,thm:rabitq,thm:reuse-ub}).
The general cases of \cref{lem:notie,lem:collinear} and \cref{thm:direct} are proved on paper, as are the step counts, the ACT case of \cref{lem:path-mass} and \cref{thm:act-lb,cor:asym-dichotomy,prop:reads,cor:linear-space}.
All 50 audited declarations compile in Lean~\texttt{v4.24.0} with Mathlib. They use only \texttt{propext}, \texttt{Classical.choice}, and \texttt{Quot.sound}, with no \texttt{sorry}, \texttt{admit}, or custom axioms.

\section{Encoding on the Multi-Bit RaBitQ Grid}
\label{app:bench}

Our C++ encoder (\cref{tab:rabitq-bench}) scans fixed-width buckets after pruning by trial roundings.

\paragraph{Pruning by the rounding residual.}
Let $\bar e$ be the squared error of any feasible reconstruction. Rounding at $t>0$ gives the residual $\mathcal E(t)=\min_{c\in\M^D}\norm{tx-c}_2^2$. Since $A^*=t_*F_*^2$ and $B^*=t_*^2F_*^2$,
\[
 \mathcal E(t)\le \norm{tx-c^*}_2^2
 =t^2(\norm x_2^2-F_*^2)+(t-t_*)^2F_*^2
 \le t^2\bar e+(t-t_*)^2\norm x_2^2.
\]
A trial can improve the bound to $\mathcal E(t)/t^2$. Otherwise, we can rule out any $t'$ with $\norm x_2^2(t'-t)^2<\mathcal E(t)-t^2\bar e$ as a possible $t_*$. For general codebooks with positive optimal gain, round $ty$ to $\mathcal C^D$ instead.

Our AVX-512 implementation evaluates up to 12 trial scales per pass in FP32.

\filbreak
\paragraph{Fixed-width scan.}
Since $F_*\ge A_f/\sqrt{B_f}$, we have $t_*=\sqrt{B^*}/F_*\le B_f/A_f$. Choose $\overline A\in[S,LS]$ with $\overline A\ge A^*$ (e.g., $LS$). Round surviving intervals outwards to buckets of power-of-two width $1/(4\overline A)\le\delta\le1/(2\overline A)$. Scan each interval in chunks of $D_0$ buckets, allowing a shorter final chunk. We use $D_0=\max\{1,\floor{D/4}\}$ at 4 bits and $D_0=D$ otherwise. Score $c^+$ at each chunk's left endpoint and update the score after each occupied bucket. This suffices because the crossings bounding an interior optimum are more than $1/A^*\ge2\delta$ apart (\cref{lem:separation}).

Since $\delta\le1/(2S)$, each coordinate crosses at most once per bucket, so $\Delta A=\sum x_i\le S$. Each crossing adds $2j=2\tau_{ij}x_i$ to $\Delta B$. At the bucket midpoint $\bar t$, $\abs{\bar t\Delta A-\sum j}\le\delta\Delta A/2\le1/4$, so $\Delta B=2\operatorname{round}(\bar t\Delta A)$. We store only $\Delta A$ when a range check confirms that its fixed-point sum fits in one word. Otherwise we also store $\sum j$.

\paragraph{Work and space.}
Let $n_{\rm p}$ count the probes. After alignment and merging, the $k$ surviving intervals are disjoint, have total length $\Lambda$ and contain $E_{\rm kept}$ crossings. They span at most $k+\Lambda/(D_0\delta)$ chunks. In each chunk, coordinate $i$ crosses at most $1+D_0\delta x_i$ times, giving at most $N+D_0\delta S\le3D/2$ crossings. Since $D_0=\Theta(D)$, the scan uses $O(D)$ space. In exact arithmetic,
\[
 E_{\rm kept}\le\min\{E,kN+\Lambda S\},\qquad
 T=O\bigl(D(1+n_{\rm p}+k)+\Lambda/\delta\bigr).
\]
After $O(m)$ initial probes, we refine the surviving intervals in batches. Charge each round's $O(1)$ probes to the widest interval in the batch ($n>D_0$ buckets). Divide it into equal parts, round their midpoints down to bucket boundaries and probe there. These cuts leave at most $\ceil{n/2}$ buckets per piece. Thus the charged intervals in each size range $2^jD_0<n\le2^{j+1}D_0$ are disjoint. With $H_0\le 1+B_f/(A_f\delta)=O(D+Nm^2)$ initial buckets, this gives at most $\sum_{j\ge0} H_0/(2^jD_0)=O(H_0/D)$ rounds. Since $k\le n_{\rm p}+1$ and $\Lambda/\delta\le H_0$, total time is $O(Dm+Nm^2)$, linear at fixed bit width.

\paragraph{Encoding benchmark.}
We timed only the computation of magnitude indices and gain for $10{,}000$ centered, rotated and normalized vectors per dataset~\cite{AumuellerEtAl2020}. We used each project's release flags with Clang~20 and AVX-512 (\texttt{-Ofast} for CAQ, \texttt{-O3} otherwise). \Cref{tab:rabitq-bench} reports the median time per vector over seven single-threaded passes with alternating method order. Pruning retained $43{,}071$ of $1{,}219{,}200{,}000$ crossings on GIST at 8 bits.

The guarantees assume exact arithmetic. Using integer cross multiplication, we verified that all five exact methods matched the optimal score from an exhaustive sweep on every input. See \texttt{anc/cpp/} for code and comparisons of CAQ round limits and RaBitQ search windows.

\begin{table}[H]
\centering
\caption{Encoding time after rotation ($\mu$s/vector). Heap merges one crossing list per nonzero coordinate with a min-heap~\cite{GaoEtAl2025}. Merge presorts magnitudes and merges one list per midpoint~\cite{Idelbayev2021}. TwoPass implements \cref{alg:rabitq}. B\&B uses \href{https://github.com/VectorDB-NTU/RaBitQ-Library/blob/d0fc40162632e77ef9c28539f1b762f9103db246/src/core/rabitq_impl.cpp}{RaBitQ-Library}'s branch-and-bound code, changing only the search interval to cover $[0,B_f/A_f]$. Ours scans fixed-width buckets after pruning. CAQ uses \href{https://github.com/howarlii/SAQ/blob/2163ebcedd0ad9c9f4de326e6ca7a860f9eafe52/saqlib/quantization/caq/caq_encoder.hpp}{SAQ}'s default limit of six rounds. Fast~\cite[Section~2.2.2]{GaoEtAl2026Comparison} rounds at the mean optimal scale of 512 normalized Gaussian vectors and refits each gain. Excess MSE is relative to the minimum.}
\label{tab:rabitq-bench}
\smallskip
\footnotesize
\setlength{\tabcolsep}{3.7pt}
\begin{tabular}{@{}lrr rrrrr rr rr@{}}
\toprule
& & & \multicolumn{5}{c}{Exact} & \multicolumn{2}{c}{Approximate} & \multicolumn{2}{c}{Excess MSE (\%)} \\
\cmidrule(lr){4-8}\cmidrule(lr){9-10}\cmidrule(l){11-12}
Dataset & $D$ & $b$ & Heap & Merge & TwoPass & B\&B & \textbf{Ours} & CAQ & Fast & CAQ & Fast \\
\midrule
SIFT & 128 & 4 & 34.79 & 16.92 & 7.92 & 7.10 & \textbf{0.850} & 1.368 & 0.074 & 2.58 & 12.0 \\
SIFT & 128 & 8 & 572.38 & 598.32 & 165.38 & 47.91 & \textbf{1.707} & 1.221 & 0.066 & 7.86 & 1622.8 \\
\addlinespace[1.5pt]
NYTimes & 256 & 4 & 80.99 & 34.67 & 17.57 & 11.77 & \textbf{1.521} & 3.790 & 0.136 & 5.10 & 6.3 \\
NYTimes & 256 & 8 & 1359.60 & 1194.29 & 336.41 & 66.88 & \textbf{2.592} & 2.781 & 0.140 & 4.52 & 703.1 \\
\addlinespace[1.5pt]
Fashion-MNIST & 784 & 4 & 297.46 & 110.38 & 57.28 & 32.06 & \textbf{4.065} & 15.322 & 0.410 & 9.01 & 2.3 \\
Fashion-MNIST & 784 & 8 & 5081.09 & 3666.67 & 1460.70 & 155.52 & \textbf{6.508} & 7.204 & 0.404 & 2.33 & 173.2 \\
\addlinespace[1.5pt]
GIST & 960 & 4 & 377.17 & 135.93 & 71.02 & 39.72 & \textbf{4.888} & 18.990 & 0.491 & 10.30 & 1.8 \\
GIST & 960 & 8 & 6459.05 & 4490.47 & 1823.36 & 193.73 & \textbf{7.978} & 8.399 & 0.495 & 2.22 & 133.0 \\
\bottomrule
\end{tabular}
\end{table}

Fast saves time with a precalibrated rounding scale. We fit each vector's scale to minimize MSE. On all four datasets, the relative MSE reduction over Fast was larger at 8 bits than at 4.

\end{document}